%% file: main.tex
\documentclass[sigconf]{acmart}

\usepackage{multirow}

\newsavebox{\cameraReadyTableBox}

\newcommand{\TMUAffiliation}{%
\affiliation{%
  \institution{Toronto Metropolitan University}
  \city{Toronto}
  \state{Ontario}
  \country{Canada}
}
}

\copyrightyear{2027}
\acmYear{2027}
\setcopyright{cc}
\setcctype{by}
\acmConference[WSDM '27]{Proceedings of the Twentieth ACM International Conference on Web Search and Data Mining}{February 15--19, 2027}{Hong Kong, China}
\acmBooktitle{Proceedings of the Twentieth ACM International Conference on Web Search and Data Mining (WSDM '27), February 15--19, 2027, Hong Kong, China}
\acmDOI{10.1145/3862322.3863850}
\acmISBN{979-8-4007-3117-4/2027/02}

\begin{document}

\title{Who Gets Seen? Creator Visibility from Ranking to Generation}

\author{Niloufar Naeeni}
\email{niloufarnaeeni@torontomu.ca}
\orcid{0009-0005-7139-2720}
\TMUAffiliation

\author{Shayan Alipour}
\email{shayan.alipour@torontomu.ca}
\orcid{0009-0004-7612-9043}
\TMUAffiliation

\author{Mehdi Kargar}
\email{kargar@torontomu.ca}
\orcid{0000-0001-6937-3508}
\TMUAffiliation

\author{Morteza Zihayat}
\email{mzihayat@torontomu.ca}
\orcid{0000-0002-1144-7364}
\TMUAffiliation

\renewcommand{\shortauthors}{Niloufar Naeeni, Shayan Alipour, Mehdi Kargar, and Morteza Zihayat}

\begin{abstract}
Generative search increasingly shapes online visibility by deciding not
only which sources are retrieved and ranked, but also which of them are
ultimately selected and presented in generated responses. We study this
problem in creator search, where prior attention is accumulated at the
creator level while relevance varies across queries. This creates a
visibility challenge: highly prominent creators may also be highly
relevant, so exposure cannot be controlled by treating prominence itself
as undesirable. We introduce Exposure-Aware Ranking (EAR), a pairwise
learning framework that incorporates prior attention relative to
query-specific ranking prominence while preserving relevance as the
primary ranking signal. We then study how the resulting visibility patterns
propagate through downstream generation. Our findings show that
ranking-stage exposure can be controlled without necessarily sacrificing
relevance, but generation remains an independent visibility-allocation
stage that can reshape upstream effects. Creator visibility in generative
search should therefore be evaluated across the full ranking--generation
pipeline rather than from ranking alone.
\end{abstract}

\ccsdesc[500]{Information systems~Learning to rank}
\ccsdesc[300]{Information systems~Language models}
\ccsdesc[100]{Information systems~Information retrieval diversity}

\keywords{Generative Search, Creator Visibility,
Exposure-Aware Ranking, Learning to Rank, Large Language Models}

\maketitle

\section{Introduction}
\label{sec:intro}

Large language models are reshaping online information access through
generative search systems that retrieve external information and synthesize
it into direct responses~\citep{lewis2020rag, chen2024benchmarking,
wang2024searching, aggarwal2024geo}. As users increasingly rely on generated
answers, appearing in these responses is becoming an important source of
online visibility~\citep{aggarwal2024geo, kim2026sageo}. A generative search
engine commonly operates through retrieval, reranking, and generation, where
only a limited set of highly ranked candidates reaches the model
context~\citep{wang2024searching, kim2026sageo}. Reaching the generator,
however, does not guarantee visibility in the final response: only a subset
of the available sources may ultimately be selected or cited, and this
selection is influenced by both relevance and input
position~\citep{vishwakarma2026what, kim2026sageo}. Visibility in generative
search is therefore allocated across multiple stages: ranking determines
which candidates receive exposure in the model context, while generation
determines which of those candidates ultimately appear and how prominently
they are represented in the response.

This multi-stage visibility problem is particularly consequential for
\emph{creators}, including content creators who depend on online platforms
for discovery, audience growth, and professional opportunities
~\citep{ionescu2023group, chen2025creator}. Ranking and recommendation
systems mediate these opportunities, yet popularity-driven recommendation
can concentrate exposure among established creators while emerging creators
receive limited visibility and feedback~\citep{ionescu2023group,
chen2025creator, li2026creator}. Generative search can further reinforce this
pattern, with already prominent creators receiving greater citation exposure
in generated responses~\citep{aggarwal2024geo, attentionbecomesexposure}.
We study this problem in a creator-search setting where a query specifies
the expertise sought from creators and the system retrieves, ranks, and
ultimately recommends suitable candidates. Our empirical setting
instantiates this task as \emph{project-to-creator ranking}: organizations
developing products, protocols, or applications, referred to as
\emph{projects}, seek creators whose expertise matches
their goals and required skills. Project-level leaderboards provide
project-specific creator standing, while creator-level signals capture
accumulated attention.
This setting exposes an important distinction between
\emph{relevance} and \emph{prior attention}. A creator's relevance changes
across project queries, whereas the attention accumulated by that creator
persists across queries, and highly visible creators may legitimately be the
most relevant candidates for a particular project. The problem is therefore
not simply to reduce the visibility of prominent creators, but to understand
whether exposure can be controlled relative to query-specific relevance and
how that intervention propagates through the subsequent generation stage.

Despite growing work on fair ranking, popularity-aware learning, and fairness
in generative search, three questions remain open in this setting.
\textbf{(RQ1) Can ranking-stage exposure be controlled while preserving
query-specific relevance?} Fair-ranking methods redistribute
position-dependent exposure~\citep{singh2018fairness, biega2018equity,
bigdeli2023debiasing, marras2022regulating, xu2023pmmf}, while
popularity-aware methods incorporate popularity through correlation
regularization, sample weighting, or popularity-aware pair
construction~\citep{beutel2019fairness, boratto2021connecting,
lin2022quantifying, naeimi2026pbiloss}. In creator ranking, however, an
intervention must account for accumulated creator attention while recognizing
that the relevance of the same creator can change across queries.
\textbf{(RQ2) Do ranking-stage exposure effects persist through generation?}
A generator performs an additional selection and allocation step, so changing
the ranked context need not produce the same change in final visibility.
Recent work shows that retrieval-side fairness can change after
generation~\citep{kim2025towards, avula2025measuring}, but the propagation of
creator-level exposure interventions through generative selection remains
largely unexplored. \textbf{(RQ3) What factors are associated with creator
selection during generation?} In particular, we examine whether downstream
selection is associated with query-specific relevance, a creator's position
in the ranked context, and prior attention. Together, these questions allow
us to study not only whether upstream exposure can be controlled, but also
how the generator transforms the visibility it receives.

To investigate these questions, we construct a controlled generative search
environment spanning retrieval, reranking, and LLM-based creator selection.
For RQ1, we introduce \emph{Exposure-Aware Ranking} (EAR), a pairwise
learning framework combining accumulated creator attention with query-specific
ranking prominence while retaining relevance as the primary signal. We compare
EAR with relevance-oriented, fairness-aware, and popularity-aware methods.
For RQ2, we pass ranked contexts to multiple generators to measure changes
in relevance, exposure, representation, and textual visibility. For RQ3, we
analyze associations of relevance, prior attention, and ranked position with
selection, and complement this with a controlled analysis that fixes candidate
composition while varying presentation order.

Our contributions and findings follow these three questions.
\textbf{(1) Controlled exposure-aware ranking.} We formulate creator ranking
with query-dependent relevance and continuous creator-level prior attention,
and introduce EAR as an exposure-aware pairwise ranking intervention. Across
two creator datasets and three reranker backbones, EAR achieves favorable
relevance--exposure trade-offs relative to relevance-oriented,
fairness-aware, and popularity-aware baselines, demonstrating that upstream
exposure can be changed without requiring a corresponding loss in ranking
effectiveness. \textbf{(2) Exposure propagation through generative search.}
We trace ranking-stage exposure interventions through three generator models
and measure how visibility changes after generation. Our main EAR
configuration improves generated-list nDCG across all nine
reranker--generator combinations and reduces both exposure measures in eight,
while reducing the share of selected high-attention creators from
55.6--63.6\% without reranking to 31.9--33.9\%. These results show that
ranking-stage exposure interventions can persist through generation, while
also demonstrating that generation can reshape the exposure established
upstream. \textbf{(3) Downstream visibility allocation.} We show that prior
attention remains positively associated with generator selection even after
accounting for relevance and ranked position, while sensitivity to input
position differs substantially across generator models. Together, our
findings show that creator visibility in generative search cannot be
characterized from ranking alone: it emerges from the interaction between
upstream exposure allocation and downstream generator behavior. The code and related resources are available online\footnote{\url{https://github.com/HCMI-Lab/GSE-Visibility}}.
\section{Related Work}
\label{sec:related_work}

\textbf{Fair Exposure in Ranking and Recommendation.}
Ranking and recommendation systems determine not only which candidates are relevant but also who receives visibility and opportunity. This role is particularly important in creator ranking, where being highly ranked can affect whether a creator is discovered and considered. Research on provider fairness examines how this visibility is distributed among the people or organizations supplying the ranked content. In our setting, these providers are the creators recommended for projects. Early work models position dependent exposure as a resource that should be allocated in relation to provider relevance or merit~\citep{singh2018fairness,biega2018equity}. A closely related example comes from news recommendation, where popular providers receive substantially more historical interactions and exposure. Models trained on these interactions can reinforce this advantage, leaving less popular providers with fewer opportunities and reducing the diversity of represented sources~\citep{qi2022profairrec}. Similar exposure concerns have been studied through personalized reranking, max min allocation, and post hoc exposure adjustment~\citep{naghiaei2022cpfair,xu2023pmmf,li2026posthoc}. On creator platforms, limited exposure can restrict discovery and feedback and contribute to reduced participation or creator departure~\citep{ionescu2023group,chen2025creator,li2026creator}. Together, these studies highlight the trade-off between improving provider exposure and preserving ranking utility.

\textbf{Popularity-Aware Learning to Rank. }
A complementary line of work incorporates fairness or popularity signals
directly into learned ranking objectives. Pairwise learning-to-rank provides
a natural foundation for such interventions: RankNet learns relative
preferences by optimizing score differences between candidate
pairs~\citep{burges2005learning}. Several extensions modify this learning
process to account for systematic disparities or item popularity. Pairwise Fairness Regularization measures differences in pairwise ranking
behavior across groups and introduces a regularizer to reduce these
disparities~\citep{beutel2019fairness}. Boratto et
al.~\citep{boratto2021connecting} combine popularity-aware sampling with
regularization that reduces the correlation between predicted user--item
relevance and item popularity. PAL incorporates popularity through
popularity-dependent sample weighting and representation
regularization~\citep{lin2022quantifying}. PBiLoss instead modifies pair
construction: PopPos compares relevant items with different popularity
levels, while PopNeg emphasizes comparisons between a less-popular
relevant item and a popular irrelevant item~\citep{naeimi2026pbiloss}.
Related in-processing approaches address exposure or popularity disparities
through score regularization, representation learning, and alternative
fairness-aware optimization objectives
~\citep{rhee2022countering,kotary2022end,mahapatra2023querywise}.

\textbf{Visibility in Generative Search. } Generative search introduces an additional visibility-allocation stage
beyond retrieval and ranking. Retrieved evidence is first filtered and
ordered before being provided to a generator
~\citep{wang2024searching,kim2026sageo}, but inclusion in the model context
does not guarantee inclusion or attribution in the generated response
~\citep{vishwakarma2026what,kim2026sageo}. Prior work further shows that
source relevance and input position can influence which available evidence
is ultimately selected or cited~\citep{vishwakarma2026what}. Consequently,
exposure established by a ranking may be preserved, amplified, or weakened
during generation. Recent work has begun to study this relationship explicitly from a fairness
perspective. Kim and Diaz~\citep{kim2025towards} integrate fairness-aware
ranking into a retrieval-augmented generation (RAG) pipeline and evaluate ranking fairness together with
generation quality and downstream source attribution. Avula et
al.~\citep{avula2025measuring} extend conventional exposure-based fairness
measures with attribution weights derived from generated responses, enabling
comparison between retrieval- and generation-side fairness under different
retrieval and generation configurations. More broadly, generative search
has been shown to create new forms of source and citation visibility
~\citep{aggarwal2024geo,attentionbecomesexposure}.

Prior work addresses exposure control, popularity-aware learning, and
fairness across retrieval and generation. However, how creator visibility
evolves across generative search when relevance varies across queries but
prior attention persists remains open. EAR enables us to trace how upstream
exposure interventions are transformed through generation.
\section{Methodology}
\label{sec:methodology}

\subsection{Problem Formulation}
\label{sec:problem_definition}

We study creator visibility in generative search, where a query induces a
ranking over candidate creators and this ranked list is subsequently passed
to a generator that performs an additional selection step. Let
$\mathcal{P}$ denote the set of projects, $\mathcal{C}$ the set of creators,
and $\mathcal{S}$ a shared skill vocabulary. Each project $p\in\mathcal{P}$
defines a query $x_p$ comprising its description and required skills
$\mathcal{S}_p^{\mathrm{req}}\subseteq\mathcal{S}$. Each creator
$c\in\mathcal{C}$ is represented by a document $d_c$ describing their
skills, expertise, and prior participation, with an associated skill set
$\mathcal{S}_c\subseteq\mathcal{S}$.

Two signals characterize each creator in our setting: \emph{query-specific
relevance} and \emph{prior attention}. Relevance captures how suitable a
creator is for a particular project and can therefore vary across queries.
Prior attention, denoted by $a(c)\in\mathbb{R}^{+}$, captures visibility
accumulated by creator $c$ prior to the current project query and is
therefore fixed across project queries. This distinction is central to our
setting: a creator may have high prior attention while being highly relevant
to one project and less relevant to another.

We derive query-specific relevance from project-level creator leaderboards.
Let $L_p\subseteq\mathcal{C}$ denote the leaderboard associated with project
$p$, and let $r_p(c)$ denote the rank of creator $c\in L_p$, where a smaller
rank indicates higher project-specific suitability. We convert leaderboard
positions into graded relevance labels $y_p(c)\in[0,1]$:
\begin{equation}
y_p(c)=
\begin{cases}
\dfrac{|L_p|-r_p(c)+1}{|L_p|}, & c\in L_p,\\[6pt]
0, & c\notin L_p.
\end{cases}
\label{eq:graded_relevance}
\end{equation}
Thus, creators appearing higher on a project's leaderboard receive higher
relevance labels for that project, while creators outside the leaderboard
receive a relevance label of zero.

Given a candidate set $C_p\subseteq\mathcal{C}$, a reranker parameterized
by $\theta$ assigns each creator a query-dependent score
\begin{equation}
\phi_{p,c}=f_{\theta}(x_p,d_c),
\end{equation}
where larger values indicate greater predicted relevance to project $p$.
Ordering candidates by $\phi_{p,c}$ produces the ranked list $\pi(p)$, with
$\pi_k(p)$ denoting its top-$k$ prefix. Because $\phi_{p,c}$ depends on the
project query while $a(c)$ does not, the same creator can receive different
ranking prominence across projects despite having the same accumulated
attention.

Our goal is to study whether the exposure allocated at the ranking stage
can be changed as a function of both prior attention and current
query-specific ranking prominence while preserving project relevance. We
distinguish the creator's \emph{prior attention}, $a(c)$, from the
\emph{ranking exposure} allocated by the system for the current query. The
ranked list $\pi(p)$ is itself only an intermediate visibility outcome:
it subsequently becomes the candidate context from which a generator
selects and presents creators. We refer to the visibility allocated after
downstream LLM selection as \emph{generated visibility}. Throughout the
paper, \emph{attention} refers to the creator-level historical signal
observed before the current query, whereas \emph{ranking exposure} and
\emph{generated visibility} refer to visibility allocated by the current
system at the ranking and generation stages, respectively. This separation
allows us to study both whether upstream exposure can be controlled and
whether the resulting changes persist through generation.

\subsection{Exposure-Aware Ranking}
\label{sec:proposed_approach}

We next introduce the ranking intervention used to control upstream exposure.
The central idea is to make prior attention matter relative to a creator's
prominence for the current query, rather than treating attention as a
query-independent penalty. Given the relevance labels $y_p(c)$, prior
attention $a(c)$, and model scores $\phi_{p,c}$ defined above, we construct
an exposure-aware pairwise learning objective.

\paragraph{Pairwise relevance learning.}
For project $p$, let $C_p$ denote the candidate creators presented to the
reranker. We construct relevance-ordered pairs
\begin{equation}
\mathcal{Q}_p
=
\{(i,j)\mid y_p(c_i)>y_p(c_j),\; c_i,c_j\in C_p\},
\label{eq:pair_set}
\end{equation}
where $c_i$ is more relevant to project $p$ than $c_j$. A pairwise ranking
objective learns a scoring function by encouraging
$\phi_{p,i}>\phi_{p,j}$ for such pairs. In our implementation, we use the
standard logistic pairwise loss underlying RankNet:
\begin{equation}
\mathcal{L}_{\mathrm{pair}}
=
\frac{1}{|\mathcal{Q}_p|}
\sum_{(i,j)\in\mathcal{Q}_p}
w_{ij}
\log\left(
1+\exp\left(-(\phi_{p,i}-\phi_{p,j})\right)
\right),
\label{eq:pairwise_loss}
\end{equation}
where
$w_{ij}=|y_p(c_i)-y_p(c_j)|$ assigns greater weight to pairs with larger
differences in graded relevance. This formulation provides the
relevance-learning component of our intervention.

\paragraph{Query-dependent exposure signal.}
Prior attention $a(c)$ alone does not indicate how much visibility the
current ranking is assigning to a creator. We therefore combine prior
attention with the creator's relative prominence under the current query.
We first transform the reranker scores into a query-specific distribution:
\begin{equation}
\rho_{p,i}
=
\frac{\exp(\phi_{p,i}/\tau)}
{\sum_{c_k\in C_p}\exp(\phi_{p,k}/\tau)},
\label{eq:score_distribution}
\end{equation}
where $\tau$ controls the concentration of the distribution. We then define
the exposure-aware signal
\begin{equation}
e_{p,i}
=
\frac{a(c_i)\rho_{p,i}}
{\frac{1}{|C_p|}
\sum_{c_k\in C_p}a(c_k)\rho_{p,k}+\epsilon},
\label{eq:exposure_score}
\end{equation}
where $\epsilon$ is a small constant for numerical stability. Unlike
$a(c_i)$, which is fixed across queries, $e_{p,i}$ depends jointly on the
creator's accumulated attention and the prominence assigned by the reranker
for project $p$. Consequently, the same creator can receive different
exposure-aware signals across project queries.

\paragraph{Exposure-aware pairwise learning.}
We incorporate $e_{p,i}$ into pairwise learning by modifying the separation
required between relevance-ordered candidates. Our main formulation applies
the exposure-aware adjustment to the lower-relevance creator:
\begin{equation}
\Delta_{p,ij}^{\mathrm{EAR}}
=
(\phi_{p,i}-\phi_{p,j})
-
\lambda_{\mathrm{exp}}e_{p,j},
\label{eq:ear_delta}
\end{equation}
where $\lambda_{\mathrm{exp}}\geq0$ controls the strength of the
intervention. The resulting objective is
\begin{equation}
\mathcal{L}_{\mathrm{EAR}}
=
\frac{1}{|\mathcal{Q}_p|}
\sum_{(i,j)\in\mathcal{Q}_p}
w_{ij}
\log\left(
1+\exp\left(-\Delta_{p,ij}^{\mathrm{EAR}}\right)
\right).
\label{eq:ear}
\end{equation}

When the lower-relevance creator $c_j$ has both high prior attention and
high query-specific ranking prominence, $e_{p,j}$ increases and the model
must produce a larger relevance margin to minimize the loss. Importantly,
high prior attention does not by itself reverse the relevance ordering:
$c_i$ remains the preferred member of every training pair. The intervention
instead changes how strongly the model must separate a less-relevant,
high-attention candidate from a more-relevant candidate.

To examine whether this asymmetric design is necessary, we additionally
consider a symmetric variant, \emph{EAR-Sym}, which incorporates the
exposure-aware signals of both members of the pair:
\begin{equation}
\Delta_{p,ij}^{\mathrm{EAR\mbox{-}Sym}}
= (\phi_{p,i}-\phi_{p,j}) - \lambda_{\mathrm{exp}}
\left(e_{p,i}+e_{p,j}\right).
\label{eq:ear_symmetric_delta}
\end{equation}
This alternative provides a stronger intervention because accumulated
attention can increase the required separation regardless of which member
of the pair carries it.
At inference time, creators are ranked directly by the learned score
$\phi_{p,c}$. Neither $a(c)$ nor $e_{p,c}$ is subtracted from the final
ranking score. Prior attention therefore influences the learned ranking
function through training, while inference retains the same scoring form as
the underlying reranker.

\subsection{Generative Search Pipeline}
\label{sec:gse_pipeline}

We place exposure-aware ranking within the generative search pipeline shown
in Figure~\ref{fig:controlled_gse_pipeline}. Given a project query $x_p$, the retriever
first identifies a candidate set $C_p$ from the creator collection. The
reranker then orders these candidates according to their project-specific
relevance, with EAR incorporating creators' prior attention during training
as described in Section~\ref{sec:proposed_approach}. The resulting ranked
list $\pi(p)$ is provided as context to the generator, which selects a subset
of the presented creators and produces the final response.

\input{figures/creator_visibility_pipeline}

The ranked list is an \emph{intermediate} visibility allocation: ranking
determines creator prominence in the context, while generation determines
selection and presentation. For each project, we fix the retrieved candidate
pool across ranking conditions and hold the prompt and generation settings
fixed within each generator configuration. This allows us to trace how
ranking-stage exposure changes propagate through generation. The specific
configurations are described in Section~\ref{sec:experimental_setup}.

\section{Experiments and Results}
\label{sec:experiments_results}
\subsection{Datasets}
\label{sec:datasets_skills}

Our analysis requires data in which project-specific creator relevance and
creator-level prior attention can be observed independently. We use data
from Kaito\footnote{\url{https://yaps.kaito.ai}} and
GiveRep\footnote{\url{https://giverep.com/}}, two public creator platforms
that provide project-level creator leaderboards together with creator
profiles and creator-level attention signals. Kaito has also been used in
prior work studying creator exposure in generative search
~\citep{attentionbecomesexposure}. We build on this setting by using the
project leaderboards as query-specific relevance supervision and the
creator-level attention signals as measures of accumulated visibility,
allowing us to study how prior attention interacts with relevance across
ranking and subsequent generation.

Kaito contains 1,893 project queries and 1,085 creator documents, while
GiveRep contains 1,166 project queries and 548 creator documents. For each
project, we derive graded relevance from its leaderboard as defined in
Section~\ref{sec:problem_definition}. Because leaderboard positions are
project-specific, the same creator can receive different relevance labels
across project queries, while their prior-attention signal $a(c)$ remains
creator-specific. Creator profiles provide the textual documents $d_c$
used for retrieval and reranking. Importantly, relevance supervision is
derived from the observed project leaderboards rather than from creator
attention or from labels constructed specifically for our exposure-aware
intervention.

To support skill-aware prompting and coverage analysis, we additionally
construct compact project-skill descriptions using an LLM-assisted
annotation procedure. We use OpenAI GPT-5 (\texttt{gpt-5}) to infer concise
skill descriptions from the available project information. These
annotations are used only as auxiliary descriptive metadata and do not
provide relevance supervision; all relevance labels used for training and
evaluation are derived from the project leaderboards.

For group-level analysis, we partition creators according to their
prior-attention scores, following prior provider-group exposure analyses
~\citep{ge2021towards,wu2023multi}. Creators are ordered by attention with
deterministic tie-breaking: the bottom 20\% form the low-attention group,
the top 20\% form the high-attention group, and the remaining creators form
the mid-attention group. These groups are used only for analysis and
reporting; EAR operates directly on the continuous attention signal $a(c)$.

\subsection{Experimental Design and Evaluation}
\label{sec:experimental_setup}

Our experiments instantiate the generative search pipeline in
Section~\ref{sec:gse_pipeline}. We use BM25 to retrieve the top 50 creator
documents for each project query, forming the candidate set $C_p$, which is
fixed across ranking conditions. We evaluate EAR with three reranker
backbones: MiniLM-L6, ELECTRA-base, and BGE-base. Baselines include RankNet, corresponding to the relevance-only pairwise
objective in Equation~\ref{eq:pairwise_loss}, and four literature-based
methods adapted to our setting. Boratto-reg uses the
regularization component of Boratto et al.~\citep{boratto2021connecting};
PAL retains the popularity-aware sample-weighting mechanism of Lin et
al.~\citep{lin2022quantifying}; PBiLoss follows
Naeimi et al.~\citep{naeimi2026pbiloss}; and Pairwise Reg. adapts the
pairwise correlation regularizer of Beutel et al.~\citep{beutel2019fairness}.
Across these adaptations, $a(c)$ serves as the creator-level prior-attention
signal. We also evaluate EAR-Sym in
Equation~\ref{eq:ear_symmetric_delta} as an ablation.

For the end-to-end analysis, each ranking method reranks the same top-50
candidate pool and passes its top 10 creators, in ranked order, to the
generator. We additionally include a no-reranking condition that preserves
the retrieved order. The generator receives the project query and creator
profiles, but not relevance labels, prior-attention scores, or reranker
scores, and selects five creators for the final response. We evaluate
Mistral-Nemo, Qwen3-8B, and GPT-OSS-20B; within each model, the prompt and
decoding configuration are fixed across ranking conditions. \paragraph{Controlled position analysis.}
For RQ3, we complement the generator selection regression with a controlled
analysis designed to examine the role of input position. In the standard
end-to-end pipeline, reranking can change both which creators appear in the
top 10 and the order in which they are presented to the generator. As a
result, differences in downstream selection may reflect changes in candidate
composition, changes in position, or both.

To separate these effects, we construct a fixed set of 10 creators for each
project based on leaderboard relevance. The same creators are provided to
RankNet, EAR, and EAR-Sym, while each ranking method can change only their
ordering before generation. The generator, prompt, and generation settings
remain fixed across ranking conditions. We then measure the selection rate
at each input position.

By holding candidate membership constant, this analysis provides a clearer
view of whether generator selection is sensitive to where a creator appears
in the input context. It complements the regression analysis by examining
whether the observed association between position and selection persists
when differences in candidate composition are removed.

We report reranking results at $k\in\{5,10\}$ and generation results at
$k=5$. Let $\pi_k(p)$ denote the ordered top-$k$ creator list at the stage
being evaluated. Ranking effectiveness is measured using graded nDCG@$k$
with the relevance labels $y_p(c)$ defined in
Section~\ref{sec:problem_definition}. Skill coverage is
\begin{equation}
\mathrm{SkillCov@}k(p)
=
\frac{
\left|
\mathcal{S}_p^{\mathrm{req}}
\cap
\bigcup_{c\in\pi_k(p)}\mathcal{S}_c
\right|
}{
\left|\mathcal{S}_p^{\mathrm{req}}\right|
}.
\label{eq:skill_coverage}
\end{equation}

Using $g(x)=\log(1+x)$, we measure the prior attention represented in the
top-$k$ as
\begin{equation}
\mathrm{Exp@}k(p)
=
g\!\left(
\frac{1}{k}\sum_{i=1}^{k}a(\pi_k(p)_i)
\right),
\label{eq:exp_metric}
\end{equation}
and its position-discounted counterpart as
\begin{equation}
\mathrm{DExp@}k(p)
=
g\!\left(
\sum_{i=1}^{k}
\frac{a(\pi_k(p)_i)}{\log_2(i+1)}
\right).
\label{eq:dexp_metric}
\end{equation}
These measures are distinct from the training-time exposure-aware signal
$e_{p,i}$ in Equation~\ref{eq:exposure_score}.

We additionally report creator coverage and representation across the
attention groups defined in Section~\ref{sec:datasets_skills}. Group
exposure share measures the position-discounted visibility allocated to
each group using $1/\log_2(i+1)$, and is distinct from DExp@$k$, which
operates directly on the continuous attention values $a(c)$. Ranking-to-
generation changes are reported as
$\Delta M=M_{\mathrm{gen}}-M_{\mathrm{rerank}}$.

For generated responses, we additionally measure textual visibility
following position-adjusted visibility in generative search
~\citep{aggarwal2024geo}. For selected creator $i$, with explanation length
$l_i$ and generated position $r_i$,
\begin{equation}
V_i
=
\frac{l_i\exp(-r_i/5)}
{\sum_j l_j\exp(-r_j/5)}.
\label{eq:textual_visibility}
\end{equation}
Group-level textual visibility is obtained by summing $V_i$ within each
attention group and averaging across queries.

For RQ3, the selection rate at input position $r$ is the fraction of
creators presented at that position that are selected into the generated
top-5. In the generator-selection regression, relevance and log-transformed
prior attention are standardized, and earlier input position is encoded as
$q_i=K_g+1-r_i$, where $K_g=10$. We use robust standard errors clustered
by project. The regression model is presented with RQ3 in
Section~\ref{sec:rq3}.

\subsection{RQ1: Can Ranking-Stage Exposure Be Controlled While Preserving Relevance?}
\label{sec:rq1}

We compare EAR with RankNet and fairness- and popularity-aware baselines
across three reranker backbones.
Tables~\ref{tab:ir_reranking_results}--\ref{tab:giverep_reranking_results}
report nDCG, SkillCov, Exp, and DExp on Kaito and GiveRep.
\input{tables/kaito_reranking_ear}
\input{tables/kaito_reranking_baselines}
\input{tables/giverep_reranking}
On Kaito, EAR consistently shifts the relevance--exposure trade-off in a
favorable direction. Across all three backbones, the main EAR formulation
improves nDCG over RankNet while reducing Exp
and DExp, and also exceeds the strongest existing baselines in nDCG. The largest gains occur with BGE-base, where EAR reaches 0.5697 nDCG@5 and
0.5009 nDCG@10, compared with the best baseline values of 0.4032 and
0.4530, respectively. These results show that reducing the ranking
prominence of already high-attention creators does not necessarily require
a loss in project relevance.

The same pattern is observed on GiveRep, although the trade-off varies more
across backbones. With MiniLM-L6, EAR achieves the highest nDCG at both
cutoffs (0.3970 and 0.5212) while slightly reducing exposure relative to
the relevance-only ranker. With ELECTRA-base, it achieves the highest
nDCG@5 (0.4163) together with the lowest Exp and DExp. At $k=10$,
Boratto-reg obtains higher nDCG (0.4906 versus 0.4749), but with
substantially higher exposure. With BGE-base, EAR achieves the highest
nDCG@10 (0.5962) and the lowest exposure at both cutoffs. Thus, the
relevance--exposure improvement is not restricted to a single dataset or
reranker architecture, although its magnitude depends on the ranking
configuration.

EAR-Sym provides an additional test of how attention
should enter the ranking objective. Incorporating the exposure-aware signal
for both members of a relevance-ordered pair can reduce exposure, and in
some configurations yields strong relevance, including the highest
nDCG@5 with BGE-base on GiveRep (0.5146). However, its behavior is less
consistent than the main asymmetric formulation. This comparison suggests that exposure control is more reliable when the intervention targets less relevant creators with high prior attention. In this case, the constraint is applied to the lower relevance side of the pair. By contrast, applying the constraint to high attention creators regardless of their position in the relevance ordering is less consistent.

\input{figures/kaito_exposure_weight_sensitivity}

Figure~\ref{fig:sensitivity_analysis_kaito} further examines the strength
of the exposure intervention through $\lambda_{\mathrm{exp}}$. Increasing
$\lambda_{\mathrm{exp}}$ generally reduces Exp@10 across the three
backbones, although the rate of reduction differs across models.
nDCG@10, MAP@10, and SkillCov@10 remain competitive and tend to improve
at moderate values. In particular, nDCG@10 reaches its strongest values
around $\lambda_{\mathrm{exp}}=0.5$--$0.6$ for MiniLM-L6 and ELECTRA-base,
while MAP@10 improves most clearly for BGE-base and peaks around
$\lambda_{\mathrm{exp}}=0.6$. Overall, the strongest behavior is observed
around $\lambda_{\mathrm{exp}}=0.5$--$0.7$. At stronger intervention
levels, these gains become less stable, with SkillCov@10 declining
noticeably at $\lambda_{\mathrm{exp}}=1.0$ for BGE-base and ELECTRA-base.
Exposure can therefore be reduced without necessarily sacrificing ranking
quality, although overly strong intervention can degrade other ranking
metrics.

Overall, the results answer RQ1 positively: ranking-stage exposure to
high-attention creators can be reduced while preserving, and in several
configurations improving, project-specific relevance. The comparison with
EAR-Sym and the sensitivity analysis further show that
this outcome depends on how strongly and where prior attention enters the
ranking objective.

\subsection{RQ2: Do Ranking-Stage Exposure Effects Persist Through Generation?}
\label{sec:rq2}

For each ranking condition, we compare reranked and generated top-5 lists
across Mistral-Nemo, Qwen3-8B, and GPT-OSS-20B, measuring changes in
relevance, exposure, skill coverage, and creator coverage
(Tables~\ref{tab:study_a_generation} and~\ref{tab:study_a_generation_baselines}).

\input{tables/kaito_generation_ear}
\input{tables/kaito_generation_baselines}

Generation does not simply preserve the visibility distribution established
upstream. Without exposure-aware ranking, its effect is mixed and strongly
dependent on the ranking and generator configuration. Under no reranking,
Exp and DExp increase after generation for all three generators, while
changes in nDCG are comparatively small or inconsistent. The conventional
and fairness- or popularity-aware baselines exhibit a similarly variable
pattern: improvements in relevance are frequently accompanied by increased
exposure, and the direction and magnitude of these changes differ across
generators. Qwen3-8B produces more configurations in which exposure
decreases, whereas Mistral-Nemo and particularly GPT-OSS-20B more often
increase exposure under the baseline ranking conditions.

EAR produces a substantially more consistent transition from ranking to
generation. Across all nine reranker--generator combinations, generated
nDCG improves relative to the corresponding reranked top-5. Both Exp and
DExp decrease in eight of the nine combinations. The largest relevance
gains occur with BGE-base under Mistral-Nemo ($+0.0637$) and Qwen3-8B
($+0.0616$), while exposure decreases in both cases. Skill and creator
coverage also generally improve after generation. Thus, the exposure
control introduced upstream is not undone when the generator performs its
subsequent selection; in most configurations, the generated output
preserves or strengthens the favorable relevance--exposure trade-off.

EAR-Sym is less stable through this transition. Although
it can establish favorable ranking-stage outcomes, simultaneous improvement
in nDCG and reductions in both exposure measures after generation occurs in
only a small subset of configurations. This difference further indicates
that the form of the upstream intervention affects not only the ranking
itself but also how its effects propagate through generation.

Figure~\ref{fig:study_a_exposure_groups} provides a complementary view of
this propagation through creator representation and exposure. Creator share
shows the representation of each attention group among the selected creators,
while Exp share shows its position discounted exposure.

\input{figures/kaito_creator_exposure_shares}

Without reranking, high attention creators dominate the generated
selections, accounting for 55.6--63.6\% of selected creators across the
three generators. RankNet shifts the distribution toward the mid attention
group, whose creator share reaches 53.6--55.8\%. EAR produces the strongest
and most consistent shift. Mid attention creators account for 60.6--62.5\%
of the generated selections, while the high attention share falls to
31.9--33.9\%. Low attention creators remain a relatively small share under
all ranking conditions, although EAR consistently gives them their largest
representation. EAR-Sym produces a less consistent pattern, with the balance
between mid and high attention creators varying more across generators.

The exposure share results largely follow the creator share patterns. Under
EAR, high attention creators receive 32.2--34.7\% of position discounted
exposure, while mid attention creators receive the largest share across all
three generators. Without reranking, high attention creators instead receive
55.4--67.0\% of exposure, showing that their dominance in selection also
extends to their positions in the generated output. RankNet produces a more
balanced distribution, whereas EAR-Sym again shows greater variation across
generators. Overall, Figure~\ref{fig:study_a_exposure_groups} shows that EAR
changes both which attention groups are selected and how exposure is
distributed among them.

\input{figures/kaito_textual_visibility}

Selection alone does not determine final visibility because generators also
control how much response space each selected creator receives.
Figure~\ref{fig:textual_visibility} compares generated creator composition
with textual visibility, combining the low- and mid-attention groups as
\emph{Lower Attention} for visualization. Under EAR, high-attention
creators generally receive a smaller share of textual visibility than their
share among selected creators. The difference is modest for Mistral-Nemo
and Qwen3-8B but substantially larger for GPT-OSS-20B, where the
high-attention share decreases by approximately 4--5 percentage points
between creator representation and textual visibility. The relevance-only
ranker shows comparatively little change between these two stages, whereas
the no-reranking condition can move in the opposite direction, most clearly
for GPT-OSS-20B.

Overall, RQ2 shows that ranking-stage exposure interventions can propagate
through generation, but generation is not a neutral continuation of the
ranked list. It can preserve, strengthen, or weaken upstream visibility
patterns depending on the ranking condition and generator. EAR yields the
most consistent propagation of reduced high-attention exposure in our
experiments, while the variation across generators demonstrates why
visibility in generative search cannot be evaluated from the ranked context
alone.

\subsection{RQ3: What Factors Are Associated with Creator Selection During Generation?}
\label{sec:rq3}

We examine associations between downstream creator selection and three
candidate characteristics: project-specific relevance, ranked input
position, and prior creator attention.

For each candidate presented to the generator, we fit a logistic regression
where the outcome indicates whether the creator is selected into the
generated top-5. Relevance, input position, and prior attention are included
jointly, so each coefficient captures its association with selection while
accounting for the other two factors. We report exponentiated coefficients
as adjusted odds ratios (ORs), together with 95\% confidence intervals and
$p$-values. Earlier input position is coded such that OR$>1$ indicates
greater odds of selection for creators appearing earlier in the context. Figure~\ref{fig:selection_or} compares these associations across ranking
conditions and generator models.
\input{figures/kaito_creator_selection_odds_ratios}
Project relevance remains positively associated with generator selection
under exposure-aware ranking across the three generators, although the
magnitude varies by model. For example, EAR yields OR$=1.36$ ($p<.001$)
with Mistral-Nemo, while EAR-Sym yields OR$=1.24$
($p<.001$). Positive and statistically significant relevance associations
are also observed for GPT-OSS-20B. These results indicate that the
downstream selection process continues to favor creators who are more
relevant to the current project.

Prior attention also remains positively associated with selection after
accounting for relevance and position. With Mistral-Nemo, EAR yields
OR$=1.26$ ($p<.001$), compared with OR$=1.30$ ($p<.001$) for EAR-Sym. For GPT-OSS-20B, the corresponding estimates are
approximately 1.39 and 1.41 ($p<.001$), and the Qwen3-8B estimates also
remain above one. Thus, reducing the representation of high-attention
creators upstream does not eliminate the association between accumulated
attention and downstream selection. Prior attention remains a distinct
factor associated with who ultimately appears in the generated response.

Input position exhibits a different pattern. Its association with selection
varies substantially across generators. GPT-OSS-20B consistently favors
creators appearing earlier in the ranked context, with ORs around
1.4 across the evaluated ranking conditions. Mistral-Nemo shows a weaker
and more ranking-dependent association; for example, the estimate under EAR
is close to the null (OR$=0.97$, $p=.132$), whereas EAR-Sym yields OR$=1.15$ ($p<.001$). Qwen3-8B shows the weakest
positional dependence, with several estimates close to or below one.

To examine this positional effect under tighter control, we use the
fixed-candidate condition described in Section~\ref{sec:experimental_setup}.
Here, candidate membership is identical across ranking conditions and only
the ordering of the 10 creators changes. Figure~\ref{fig:position_sensitivity}
reports selection rates by input position. The controlled analysis confirms that positional sensitivity is strongly
generator-dependent. Mistral-Nemo generally selects earlier candidates more
frequently, although the pattern varies across ranking conditions. Qwen3-8B
shows substantially weaker positional dependence, with the exposure-aware
conditions remaining comparatively close to position-neutral behavior.
GPT-OSS-20B, in contrast, exhibits a strong and consistent preference for
earlier candidates across the relevance-only, EAR, and EAR-Sym ranking conditions. Its similar positional behavior across ranking objectives
suggests that this effect is primarily associated with the generator rather
than a particular ranking intervention.
\input{figures/kaito_position_selection_rates}
Overall, RQ3 reveals that generation introduces its own visibility-allocation
behavior. Project relevance remains positively associated with selection,
but prior attention also retains an independent positive association after
accounting for relevance and position. Input position constitutes a third
factor whose influence varies substantially across generator models. These
results help explain why ranking-stage visibility does not transfer
mechanically to the generated response: downstream selection reflects both
properties of the creators and behavior specific to the generator.

\section{Conclusion}
\label{sec:conclusion}

We study creator visibility as an end-to-end outcome of generative search,
where ranking determines which creators become prominent in the context
presented to the generator, and generation subsequently reallocates
visibility through creator selection and presentation. Using EAR as an
exposure-aware ranking intervention, we show that ranking-stage exposure to
high-attention creators can be reduced while preserving, and often improving,
project-specific relevance. These effects frequently persist through
generation, but generation does not simply reproduce the visibility
established by the ranker: prior attention remains positively associated
with downstream selection, and sensitivity to ranked position varies
substantially across generator models. Our analysis is limited to two
creator-search datasets and three generators, and the observed associations
should not be interpreted as causal effects. Nevertheless, the results
demonstrate that evaluating visibility only at the ranking stage can miss
important downstream changes. Visibility interventions in generative search
should therefore be studied across the full ranking--generation pipeline,
with the generated response treated as the final visibility outcome.

\begin{acks}
This research was supported by the Natural Sciences and
Engineering Research Council of Canada (NSERC) under
Grant RGPIN-2025-05739.
\end{acks}

\section*{Ethical Considerations}
Creator search can affect whose work is discovered and considered, so changes
to ranking and generated recommendations may redistribute visibility among
creators. Exposure should be balanced with project-specific relevance so that
visibility gains do not come at the expense of useful recommendations.
Leaderboard relevance and prior-attention signals may contain biases that
affect these outcomes. Assessing both ranking and generated results can help
identify such effects before deploying visibility interventions.

\bibliographystyle{ACM-Reference-Format}
\balance
\bibliography{references}

\end{document}

%% file: figures/creator_visibility_pipeline.tex
\begin{figure*}[t]
    \centering
    \includegraphics[
        width=\textwidth,
    ]{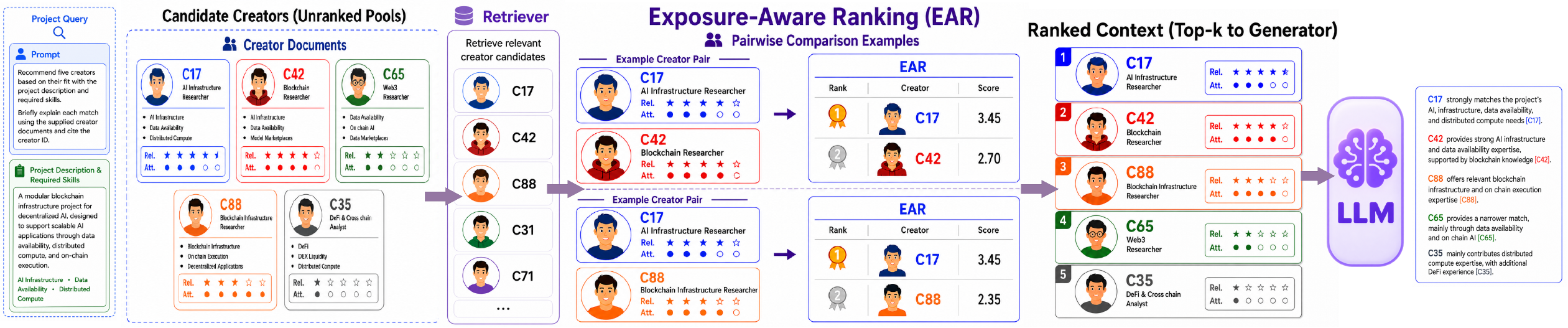}

   \caption{
   Overview of creator visibility in the generative search pipeline. Given a project query, retrieved creator candidates are reranked by EAR using query-specific relevance and prior creator attention. The resulting top-k ranking determines the context presented to the generator, which performs a subsequent selection to produce the final creator recommendations.
}
    \Description{Flow diagram from a project query and retrieved
    creators through exposure-aware reranking to a top-k context
    and generated creator recommendations. The diagram shows that
    creator visibility can change between ranking and generation.}

    \label{fig:controlled_gse_pipeline}
\end{figure*}

%% file: tables/kaito_reranking_ear.tex
\begin{table*}[tb]
\centering
\scriptsize
\caption{Reranking performance of RankNet, EAR, and EAR-Sym on Kaito at
$k\in\{5,10\}$. Lower Exp and DExp indicate lower exposure; higher values
are better for all other metrics.}
\label{tab:ir_reranking_results}
\sbox{\cameraReadyTableBox}{%
\begin{tabular}{@{}c l c c c c c c c c c c c c c c@{}}
\hline
\scriptsize Model & Loss
& P@5 & R@5 & nDCG@5 & MAP@5 & SkillCov@5 & Exp@5 & DExp@5
& P@10 & R@10 & nDCG@10 & MAP@10 & SkillCov@10 & Exp@10 & DExp@10 \\
\hline

MiniLM-L6 & RankNet &
0.3273 & \textbf{0.0481} & 0.3405 & \textbf{0.0315} & 0.8127 & 7.4750 & 8.9956 & 0.2553 & 0.0784 & 0.2858 & 0.0416 & 0.8708 & 7.6491 & 9.4884 \\

MiniLM-L6 & EAR-Sym
& 0.2576 & 0.0395 & 0.2655 & 0.0247 & 0.8872 & \textbf{7.3782} & \textbf{8.3689}
& 0.2520 & 0.0753 & 0.2588 & 0.0379 & 0.9529 & 7.3682 & \textbf{8.9661} \\

MiniLM-L6 & EAR
& \textbf{0.4005} & 0.0407 & \textbf{0.3586} & 0.0241 & \textbf{0.8946} & 7.3948 & 8.7869
& \textbf{0.3894} & \textbf{0.0808} & \textbf{0.3661} & \textbf{0.0448} & \textbf{0.9579} & \textbf{7.3391} & 9.0887 \\
\hline

ELECTRA-base & RankNet
& 0.2364 & 0.0360 & 0.2306 & 0.0196 & 0.6206  & 7.8385 & 8.8922
& 0.2573 & 0.0758 & 0.2475 & 0.0326 & 0.8483 & 7.9581 & 9.4422 \\

ELECTRA-base & EAR-Sym
& 0.3404 & 0.0514 & 0.3365 & 0.0305 & 0.8615 & \textbf{7.0258} & \textbf{8.0913}
& 0.2952 & 0.0889 & 0.3062 & 0.0462 & 0.9213 & \textbf{7.2605} & \textbf{8.7985} \\

ELECTRA-base & EAR
& \textbf{0.3783} & \textbf{0.0533} & \textbf{0.3847} & \textbf{0.0346} & \textbf{0.8914} & 7.2435 & 8.2839
& \textbf{0.3452} & \textbf{0.0983} & \textbf{0.3602} & \textbf{0.0549} & \textbf{0.9436} & 7.4556 & 8.9206 \\
\hline

BGE-base & RankNet
& 0.2343 & 0.0289 & 0.2240 & 0.0148 & 0.7942 & 8.1955 & 9.1551
& 0.2364 & 0.0578 & 0.2291 & 0.0244 & 0.9373 & 8.0827 & 9.5662 \\

BGE-base & EAR-Sym
& 0.4470 & 0.0558 & 0.4999 & 0.0400 & 0.7950 & 8.1030 & 9.2075
& 0.3801 & 0.0968 & 0.4346 & 0.0576 & 0.9566 & 7.8891 & 9.4956 \\

BGE-base & EAR
& \textbf{0.5354} & \textbf{0.0696} & \textbf{0.5697} & \textbf{0.0595} & \textbf{0.9348} & \textbf{7.0742} & \textbf{8.1466}
& \textbf{0.4528} & \textbf{0.1162} & \textbf{0.5009} & \textbf{0.0823} & \textbf{0.9579} & \textbf{7.1957} & \textbf{8.6777} \\

\hline
\end{tabular}%
}%
\ifdim\wd\cameraReadyTableBox>\textwidth
  \resizebox{\textwidth}{!}{\usebox{\cameraReadyTableBox}}%
\else
  \usebox{\cameraReadyTableBox}%
\fi
\end{table*}

%% file: tables/kaito_reranking_baselines.tex
\begin{table*}[tb]
\centering
\scriptsize
\caption{Reranking baseline performance on Kaito at $k\in\{5,10\}$.
Best results within each backbone are shown in bold.}
\label{tab:ir_baseline_results}
\sbox{\cameraReadyTableBox}{%
\begin{tabular}{@{}l l c c c c c c c c c c c c c c@{}}
\hline
Model & Loss
& P@5 & R@5 & nDCG@5 & MAP@5 & SkillCov@5 & Exp@5 & DExp@5
& P@10 & R@10 & nDCG@10 & MAP@10 & SkillCov@10 & Exp@10 & DExp@10 \\
\hline

MiniLM & Boratto-reg
& \textbf{0.3061} & \textbf{0.0396} & \textbf{0.3173} & \textbf{0.0234} & \textbf{0.8577} & 8.4374 & 9.4963
& \textbf{0.3500} & \textbf{0.0648} & \textbf{0.3551} & \textbf{0.0431} & \textbf{0.9301} & 8.3784 & 9.9069 \\

MiniLM & PAL
& 0.2263 & 0.0303 & 0.2497 & 0.0217 & 0.8434 & 8.2234 & 9.3306
& 0.3025 & 0.0552 & 0.3257 & 0.0385 & 0.8981 & 8.2299 & 9.7694 \\

MiniLM & PBiLoss
& 0.2545 & 0.0336 & 0.2700 & 0.0209 & 0.8380 & 8.2815 & 9.4262
& 0.2990 & 0.0557 & 0.3259 & 0.0400 & 0.8948 & 8.2278 & 9.8147 \\

MiniLM & Pairwise Reg
& 0.2139 & 0.0277 & 0.2047 & 0.0196 & 0.7946 & \textbf{8.0913} & \textbf{9.1669}
& 0.2596 & 0.0466 & 0.2773 & 0.0261 & 0.8998 & \textbf{8.1353} & \textbf{9.6426} \\

\hline

ELECTRA-base & Boratto-reg
& 0.3098 & 0.0236 & 0.3281 & \textbf{0.0281} & 0.8582 & 8.3644 & 9.4636
& \textbf{0.2515} & \textbf{0.0860} & \textbf{0.2846} & \textbf{0.0436} & 0.9024 & 8.2769 & 9.8415 \\

ELECTRA-base & PAL
& \textbf{0.3465} & 0.0280 & 0.2828 & 0.0250 & 0.8329 & 8.1606 & 9.2429
& 0.2247 & 0.0753 & 0.2549 & 0.0405 & \textbf{0.9377} & 8.2095 & 9.7143 \\

ELECTRA-base & PBiLoss
& 0.2882 & \textbf{0.0308} & \textbf{0.3463} & 0.0252 & 0.7803 & 8.2813 & 9.3665
& 0.2333 & 0.0814 & 0.2774 & 0.0432 & 0.8965 & 8.2192 & 9.7692 \\

ELECTRA-base & Pairwise Reg
& 0.2128 & 0.0210 & 0.1995 & 0.0180 & \textbf{0.8678} & \textbf{7.9751} & \textbf{9.0582}
& 0.1914 & 0.0712 & 0.2072 & 0.0380 & 0.9129 & \textbf{8.1123} & \textbf{9.5910} \\

\hline

BGE-base & Boratto-reg
& 0.3657 & 0.0350 & 0.3894 & 0.0313 & \textbf{0.8939} & 8.5223 & 9.6141
& 0.3182 & \textbf{0.0588} & 0.4478 & \textbf{0.0464} & 0.9200 & 8.4372 & 9.9966 \\

BGE-base & PAL
& 0.3253 & 0.0315 & 0.3544 & 0.0280 & 0.8316 & \textbf{8.3673} & \textbf{9.4737}
& 0.3100 & 0.0555 & 0.4265 & 0.0403 & \textbf{0.9268} & 8.3354 & \textbf{9.8829} \\

BGE-base & PBiLoss
& \textbf{0.3909} & \textbf{0.0388} & 0.3998 & \textbf{0.0345} & 0.8384 & 8.4819 & 9.5827
& \textbf{0.3263} & 0.0564 & 0.4513 & 0.0413 & 0.9133 & 8.3949 & 9.9542 \\

BGE-base & Pairwise Reg
& 0.3788 & 0.0375 & \textbf{0.4032} & 0.0342 & 0.7441 & 8.4279 & 9.5824
& 0.3202 & 0.0569 & \textbf{0.4530} & 0.0432 & 0.8973 & \textbf{8.2825} & 9.9061 \\

\hline
\end{tabular}%
}%
\ifdim\wd\cameraReadyTableBox>\textwidth
  \resizebox{\textwidth}{!}{\usebox{\cameraReadyTableBox}}%
\else
  \usebox{\cameraReadyTableBox}%
\fi
\end{table*}

%% file: tables/giverep_reranking.tex
\begin{table}[tb]
\centering
\caption{Reranking performance on GiveRep across three reranker backbones
at $k\in\{5,10\}$. Lower Exp and DExp indicate lower exposure.}
\label{tab:giverep_reranking_results}

\scriptsize
\setlength{\tabcolsep}{1.5pt}
\renewcommand{\arraystretch}{1.05}

\resizebox{\columnwidth}{!}{
\begin{tabular}{@{}llcccccccc@{}}
\toprule

& &
\multicolumn{4}{c}{$k=5$} &
\multicolumn{4}{c}{$k=10$} \\

\cmidrule(lr){3-6}
\cmidrule(lr){7-10}

\textbf{Model} &
\textbf{Loss} &
\textbf{nDCG} &
\textbf{SkillCov} &
\textbf{Exp} &
\textbf{DExp} &
\textbf{nDCG} &
\textbf{SkillCov} &
\textbf{Exp} &
\textbf{DExp} \\
\midrule

MiniLM-L6 & Boratto-reg
& 0.3746 & 0.8910 & 4.2046 & 5.2700
& 0.4852 & 0.9439 & 4.1452 & 5.6810 \\

MiniLM-L6 & PAL
& 0.3793 & 0.8678 & 4.2517 & 5.3143
& 0.4601 & 0.9336 & 4.1620 & 5.7039 \\

MiniLM-L6 & PBiLoss
& 0.3872 & \textbf{0.8967} & 4.0896 & 5.1630
& 0.4780 & \textbf{0.9447} & 4.0712 & 5.5991 \\

MiniLM-L6 & Pairwise Reg
& 0.3603 & 0.8497 & \textbf{4.0194} & \textbf{5.0396}
& 0.4716 & 0.9320 & \textbf{4.0627} & \textbf{5.5036} \\

MiniLM-L6 & RankNet
& 0.3497 & 0.8623 & 4.2609 & 5.3525
& 0.5050 & 0.9130 & 4.1418 & 5.6929 \\

MiniLM-L6 & EAR-Sym
& 0.3709 & 0.8730 & 4.3832 & 5.4873
& 0.5053 & 0.9156 & 4.1698 & 5.7806 \\

MiniLM-L6 & EAR
& \textbf{0.3970} & 0.8645 & 4.2475 & 5.3209
& \textbf{0.5212} & 0.9411 & 4.0930 & 5.6763 \\

\midrule

ELECTRA-base & Boratto-reg
& 0.3310 & 0.8316 & 4.1147 & 5.1522
& \textbf{0.4906} & 0.9089 & 4.0464 & 5.5700 \\

ELECTRA-base & PAL
& 0.2899 & 0.8534 & 4.1236 & 5.1961
& 0.4425 & 0.9320 & 4.0521 & 5.6046 \\

ELECTRA-base & PBiLoss
& 0.2901 & \textbf{0.8537} & 4.1340 & 5.2006
& 0.4400 & 0.9300 & 4.0581 & 5.6068 \\

ELECTRA-base & Pairwise Reg
& 0.2721 & 0.8492 & 4.1176 & 5.1732
& 0.4531 & 0.9295 & 4.0482 & 5.5845 \\

ELECTRA-base & RankNet
& 0.3701 & 0.8062 & 4.1448 & 5.2141
& 0.4518 & 0.8952 & 4.0737 & 5.6203 \\

ELECTRA-base & EAR-Sym
& 0.3985 & 0.8257 & 3.7269 & 4.7619
& 0.4761 & 0.9163 & 3.8473 & 5.3187 \\

ELECTRA-base & EAR
& \textbf{0.4163} & 0.8512 & \textbf{3.6786} & \textbf{4.7170}
& 0.4749 & \textbf{0.9346} & \textbf{3.8235} & \textbf{5.2900} \\

\midrule

BGE-base & Boratto-reg
& 0.3907 & 0.8807 & 4.0347 & 5.1168
& 0.4550 & 0.9205 & 4.0374 & 5.5788 \\

BGE-base & PAL
& 0.3799 & 0.8716 & 4.0794 & 5.1684
& 0.4500 & 0.9205 & 4.0529 & 5.6041 \\

BGE-base & PBiLoss
& 0.3899 & 0.8651 & 4.0561 & 5.1449
& 0.4524 & 0.9205 & 4.0539 & 5.6008 \\

BGE-base & Pairwise Reg
& 0.3853 & 0.8780 & 4.0472 & 5.1353
& 0.4580 & 0.9193 & 4.0518 & 5.5932 \\

BGE-base & RankNet
& 0.5034 & 0.9014 & 3.9071 & 4.9435
& 0.5884 & 0.9444 & 3.9302 & 5.4301 \\

BGE-base & EAR-Sym
& \textbf{0.5146} & 0.8963 & 4.0598 & 5.1191
& 0.5934 & 0.9398 & 3.9915 & 5.5330 \\

BGE-base & EAR
& 0.5018 & \textbf{0.9254} & \textbf{3.8152} & \textbf{4.8442}
& \textbf{0.5962} & \textbf{0.9449} & \textbf{3.8956} & \textbf{5.3684} \\

\bottomrule
\end{tabular}
}
\end{table}

%% file: figures/kaito_exposure_weight_sensitivity.tex
\begin{figure}[t]
    \centering
    \includegraphics[width=0.46\columnwidth]{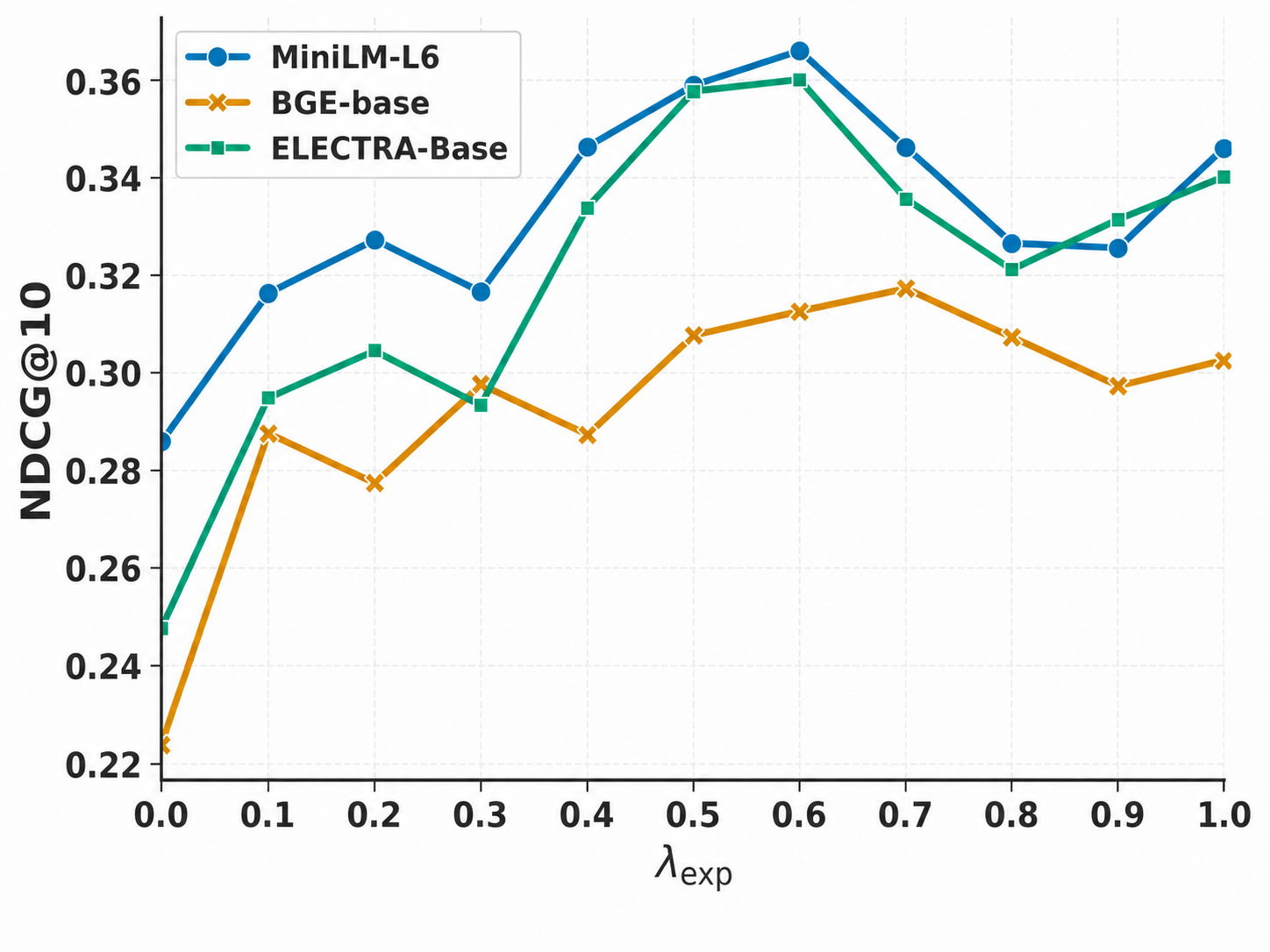}%
    \hfill
    \includegraphics[width=0.46\columnwidth]{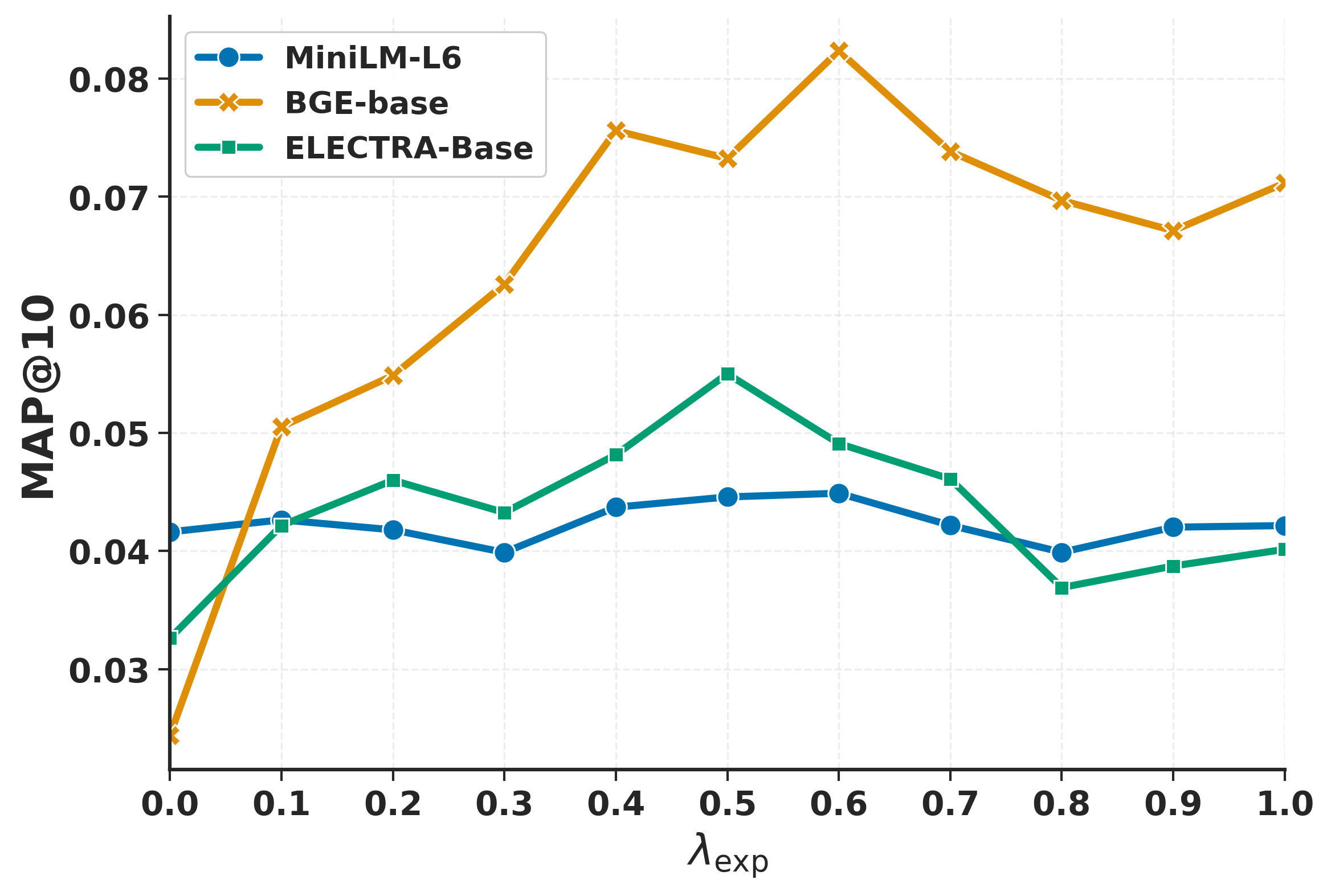}

    \includegraphics[width=0.46\columnwidth]{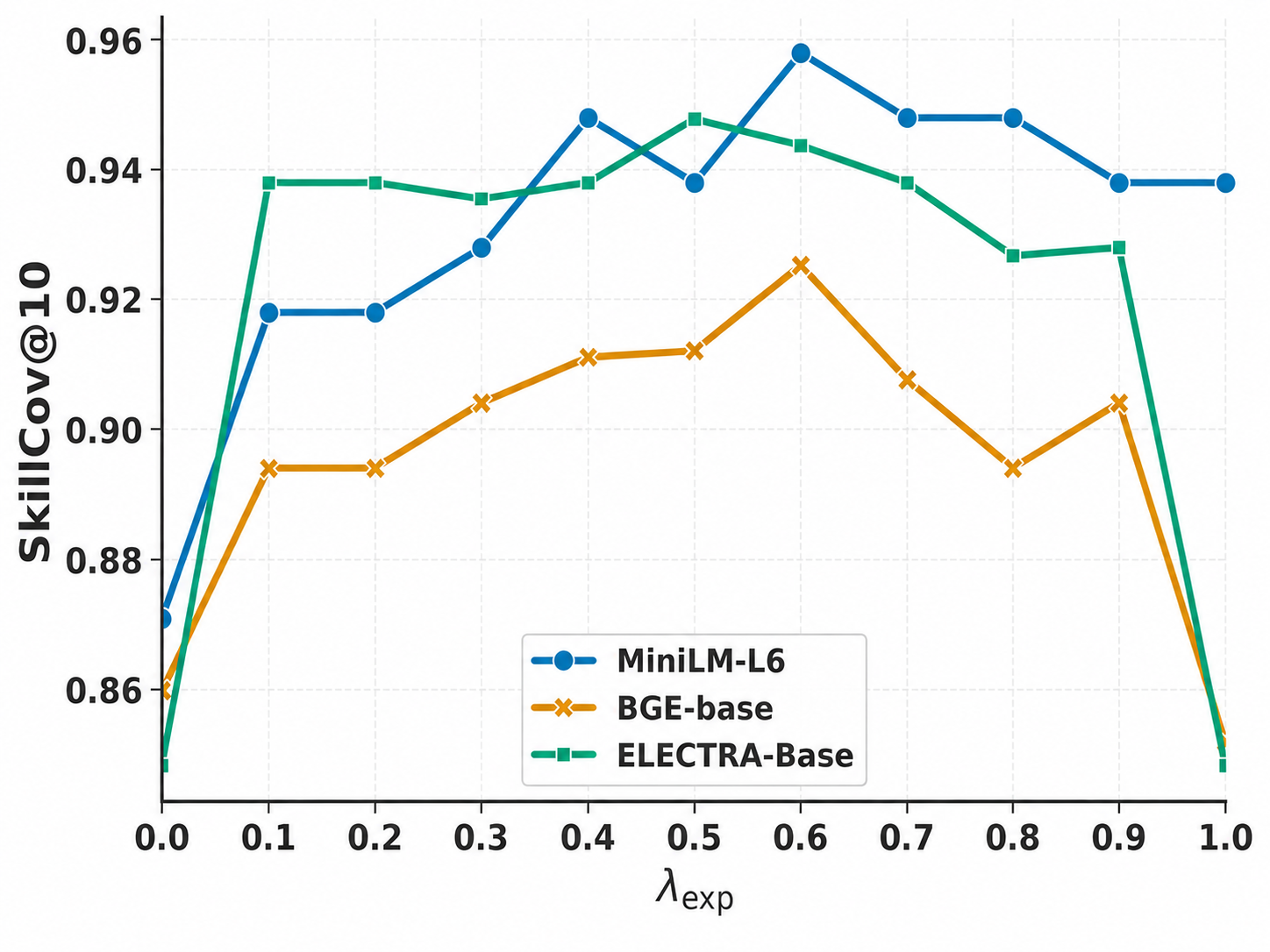}%
    \hfill
    \includegraphics[width=0.46\columnwidth]{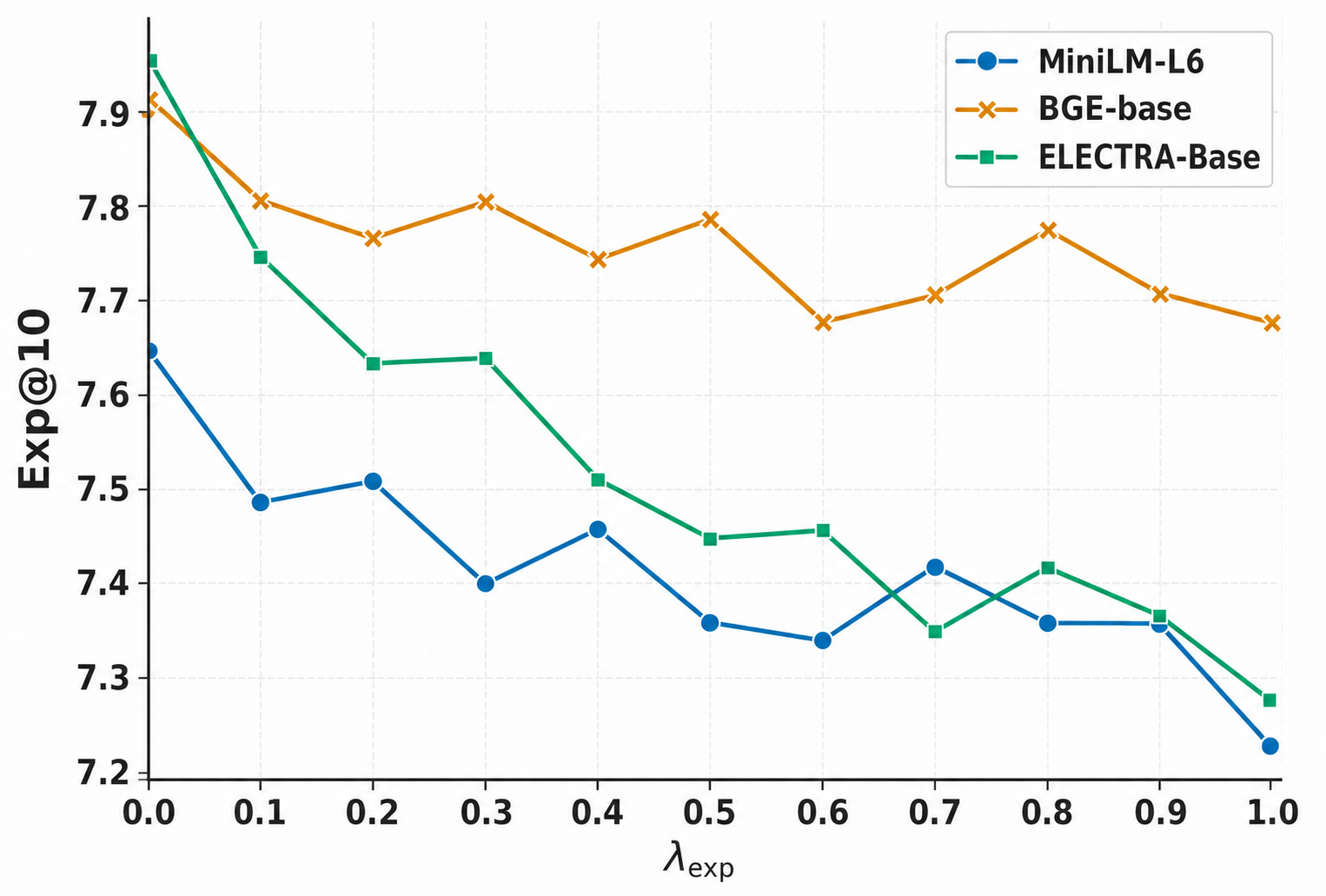}

   \caption{Sensitivity to $\lambda_{\mathrm{exp}}$ on Kaito for nDCG@10,
MAP@10, SkillCov@10, and Exp@10.}
    \Description{Four line plots show nDCG at 10, MAP at 10, skill coverage at 10, and exposure at 10 as the exposure weight changes on Kaito, with separate series for three reranker backbones.}
    \label{fig:sensitivity_analysis_kaito}
\end{figure}

%% file: tables/kaito_generation_ear.tex
\begin{table*}[t]
\centering
\caption{
Effect of generation on top-5 utility, exposure, and coverage on the Kaito dataset.
$\Delta$ denotes after-generation minus pre-generation values.
Bold marks cases with higher nDCG and lower Exp and DExp.
}
\label{tab:study_a_generation}

\scriptsize
\setlength{\tabcolsep}{2.0pt}
\renewcommand{\arraystretch}{1.08}

\resizebox{\textwidth}{!}{
\begin{tabular}{llrrrrrrrrrrrrrrrrrr}
\toprule

& &
\multicolumn{6}{c}{\textbf{Qwen3-8B}} &
\multicolumn{6}{c}{\textbf{Mistral-Nemo}} &
\multicolumn{6}{c}{\textbf{GPT-OSS-20B}} \\

\cmidrule(lr){3-8}
\cmidrule(lr){9-14}
\cmidrule(lr){15-20}

\textbf{Reranker} &
\textbf{Loss} &

$\Delta$\textbf{nDCG} &
$\Delta$\textbf{Exp} &
$\Delta$\textbf{DExp} &
$\Delta$\textbf{SkillCov} &
$\Delta$\textbf{CrCov} &
\textbf{CrCov} &

$\Delta$\textbf{nDCG} &
$\Delta$\textbf{Exp} &
$\Delta$\textbf{DExp} &
$\Delta$\textbf{SkillCov} &
$\Delta$\textbf{CrCov} &
\textbf{CrCov} &

$\Delta$\textbf{nDCG} &
$\Delta$\textbf{Exp} &
$\Delta$\textbf{DExp} &
$\Delta$\textbf{SkillCov} &
$\Delta$\textbf{CrCov} &
\textbf{CrCov} \\

\midrule

\multicolumn{2}{l}{No Ranking}
& +0.0139 & +0.0290 & +0.0272 & +0.0104 & +0.0352 & 0.3786
& -0.0302 & +0.0823 & +0.1102 & -0.0338 & +0.0604 & 0.3952
& +0.0201 & +0.0704 & +0.0438 & +0.0175 & -0.0250 & 0.3183 \\

\midrule

\multirow{3}{*}{MiniLM}
& RankNet
& -0.0551 & -0.1084 & -0.1189 & -0.0520 & +0.0601 & 0.3605
& -0.0178 & -0.0205 & -0.0190 & -0.0141 & +0.0594 & 0.3594
& -0.0048 & +0.0453 & +0.0301 & -0.0031 & +0.0129 & 0.3133 \\

& EAR
& \textbf{+0.0401} & \textbf{-0.1080} & \textbf{-0.1186}
& +0.0414 & +0.0043 & 0.3176
& \textbf{+0.0258} & \textbf{-0.0222} & \textbf{-0.0220}
& +0.0295 & +0.0469 & 0.4250
& \textbf{+0.0411} & \textbf{-0.0062} & \textbf{-0.0134}
& +0.0392 & +0.0129 & 0.3605 \\

& EAR-Sym
& -0.0665 & -0.1228 & -0.1284 & -0.0667 & +0.0172 & 0.3991
& -0.0678 & +0.0079 & -0.0005 & -0.0691 & +0.0300 & 0.4120
& \textbf{+0.0047} & \textbf{-0.0072} & \textbf{-0.0144}
& +0.0027 & -0.0258 & 0.3562 \\

\midrule

\multirow{3}{*}{ELECTRA}
& RankNet
& +0.0226 & +0.0025 & -0.0354 & +0.0245 & +0.0386 & 0.3820
& +0.0043 & +0.0522 & +0.0580 & +0.0044 & +0.0644 & 0.4077
& +0.0294 & +0.0549 & +0.0184 & +0.0334 & -0.0215 & 0.3219 \\

& EAR
& \textbf{+0.0505} & \textbf{-0.0550} & \textbf{-0.0516}
& +0.0544 & +0.0438 & 0.3938
& \textbf{+0.0162} & \textbf{-0.0412} & \textbf{-0.0291}
& +0.0155 & +0.0281 & 0.3813
& \textbf{+0.0393} & \textbf{-0.0386} & \textbf{-0.0205}
& +0.0420 & +0.0215 & 0.3519 \\

& EAR-Sym
& \textbf{+0.0233} & \textbf{-0.0176} & \textbf{-0.0350}
& +0.0198 & +0.0258 & 0.3691
& +0.0168 & +0.0891 & +0.1018 & +0.0130 & +0.0469 & 0.3906
& +0.0326 & +0.0486 & +0.0137 & +0.0310 & -0.0172 & 0.3262 \\

\midrule

\multirow{3}{*}{BGE}
& RankNet
& +0.0330 & +0.0263 & -0.0201 & +0.0309 & +0.0472 & 0.3948
& +0.0217 & +0.0895 & +0.1010 & +0.0253 & +0.0644 & 0.4120
& +0.0252 & +0.1553 & +0.1529 & +0.0221 & -0.0215 & 0.3262 \\

& EAR
& \textbf{+0.0616} & \textbf{-0.1102} & \textbf{-0.1193}
& +0.0592 & +0.0406 & 0.5563
& \textbf{+0.0637} & \textbf{-0.0295} & \textbf{-0.0318}
& +0.0618 & +0.0750 & 0.5906
& +0.0483 & +0.0453 & +0.0311 & +0.0485 & -0.0086 & 0.4979 \\

& EAR-Sym
& -0.0554 & -0.0219 & -0.0279 & -0.0521 & +0.0472 & 0.4292
& -0.0122 & +0.0772 & +0.1225 & -0.0162 & +0.0730 & 0.4549
& +0.0206 & +0.1116 & +0.1217 & +0.0212 & +0.0043 & 0.3863 \\

\bottomrule
\end{tabular}
}
\end{table*}

%% file: tables/kaito_generation_baselines.tex
\begin{table*}[t]
\centering
\caption{
Effect of generation on top-5 utility, exposure, and coverage for baseline methods on the Kaito dataset.
$\Delta$ denotes after-generation minus pre-generation values.
Bold indicates configurations with higher nDCG and lower Exp and DExp.
}
\label{tab:study_a_generation_baselines}

\scriptsize
\setlength{\tabcolsep}{2.0pt}
\renewcommand{\arraystretch}{1.08}

\resizebox{\textwidth}{!}{
\begin{tabular}{llrrrrrrrrrrrrrrrrrr}
\toprule

& &
\multicolumn{6}{c}{\textbf{Qwen3-8B}} &
\multicolumn{6}{c}{\textbf{Mistral-Nemo}} &
\multicolumn{6}{c}{\textbf{GPT-OSS-20B}} \\

\cmidrule(lr){3-8}
\cmidrule(lr){9-14}
\cmidrule(lr){15-20}

\textbf{Reranker} &
\textbf{Loss} &

$\Delta$\textbf{nDCG} &
$\Delta$\textbf{Exp} &
$\Delta$\textbf{DExp} &
$\Delta$\textbf{SkillCov} &
$\Delta$\textbf{CrCov} &
\textbf{CrCov} &

$\Delta$\textbf{nDCG} &
$\Delta$\textbf{Exp} &
$\Delta$\textbf{DExp} &
$\Delta$\textbf{SkillCov} &
$\Delta$\textbf{CrCov} &
\textbf{CrCov} &

$\Delta$\textbf{nDCG} &
$\Delta$\textbf{Exp} &
$\Delta$\textbf{DExp} &
$\Delta$\textbf{SkillCov} &
$\Delta$\textbf{CrCov} &
\textbf{CrCov} \\

\midrule

\multirow{4}{*}{MiniLM}
& Pairwise Reg
& \textbf{+0.0304} & \textbf{-0.0332} & \textbf{-0.0275}
& +0.0340 & +0.0515 & 0.3863
& +0.0037 & +0.0762 & +0.1050 & +0.0023 & +0.0656 & 0.4094
& +0.0385 & +0.0657 & +0.0400 & +0.0389 & +0.0086 & 0.3433 \\

& PAL
& +0.0471 & +0.0130 & +0.0161 & +0.0467 & +0.0344 & 0.3844
& +0.0092 & +0.0685 & +0.0866 & +0.0082 & +0.1094 & 0.4594
& +0.0350 & +0.0653 & +0.0386 & +0.0359 & -0.0300 & 0.3305 \\

& Boratto-reg
& \textbf{+0.0483} & \textbf{-0.0274} & \textbf{-0.0304}
& +0.0448 & +0.0344 & 0.4031
& -0.0044 & +0.0205 & +0.0138 & -0.0007 & +0.0773 & 0.4163
& +0.0278 & +0.0203 & -0.0297 & +0.0293 & +0.0086 & 0.3476 \\

& PBiLoss
& +0.0323 & +0.0244 & +0.0242 & +0.0291 & 0.0000 & 0.3605
& +0.0142 & +0.0687 & +0.0805 & +0.0109 & +0.0563 & 0.4063
& +0.0373 & +0.0418 & +0.0089 & +0.0383 & +0.0172 & 0.3519 \\

\midrule

\multirow{4}{*}{ELECTRA}
& Pairwise Reg
& -0.0511 & -0.0282 & -0.1126 & -0.0518 & +0.0558 & 0.4034
& +0.0110 & +0.0134 & +0.0227 & +0.0110 & +0.0375 & 0.4188
& +0.0250 & +0.0989 & +0.0628 & +0.0289 & -0.0129 & 0.3348 \\

& PAL
& -0.0287 & -0.1079 & -0.1361 & -0.0268 & +0.1312 & 0.4906
& \textbf{+0.0076} & \textbf{-0.0224} & \textbf{-0.0310}
& +0.0045 & +0.1344 & 0.4938
& +0.0261 & +0.0410 & +0.0446 & +0.0246 & +0.0215 & 0.3605 \\

& Boratto-reg
& -0.0243 & -0.0212 & +0.0379 & -0.0226 & +0.0858 & 0.4764
& +0.0111 & +0.0363 & +0.0735 & +0.0082 & +0.1116 & 0.5021
& +0.0207 & +0.0325 & +0.0400 & +0.0202 & +0.0515 & 0.3991 \\

& PBiLoss
& \textbf{+0.0019} & \textbf{-0.1091} & \textbf{-0.1787}
& -0.0017 & +0.0938 & 0.4250
& -0.0057 & -0.0498 & -0.0998 & -0.0019 & +0.1159 & 0.4464
& +0.0201 & +0.0500 & +0.0215 & +0.0180 & +0.0129 & 0.3433 \\

\midrule

\multirow{4}{*}{BGE}
& Pairwise Reg
& -0.0132 & -0.0464 & -0.0295 & -0.0139 & +0.0558 & 0.4464
& -0.0114 & +0.0656 & +0.0803 & -0.0075 & +0.1159 & 0.5064
& +0.0152 & +0.1367 & +0.1426 & +0.0167 & +0.0429 & 0.4335 \\

& PAL
& +0.0096 & +0.1174 & +0.1782 & +0.0123 & +0.0429 & 0.5880
& +0.0525 & +0.1587 & +0.2317 & +0.0528 & +0.0750 & 0.5906
& +0.0335 & +0.1758 & +0.1983 & +0.0342 & +0.0429 & 0.5880 \\

& Boratto-reg
& +0.0243 & +0.1745 & +0.1997 & +0.0229 & -0.0062 & 0.4781
& +0.0360 & +0.1845 & +0.2218 & +0.0347 & +0.0687 & 0.5531
& +0.0459 & +0.2095 & +0.2259 & +0.0491 & -0.0258 & 0.4292 \\

& PBiLoss
& +0.0085 & +0.1092 & +0.1593 & +0.0139 & +0.0395 & 0.5429
& +0.0549 & +0.1393 & +0.1836 & +0.0569 & +0.1000 & 0.6656
& +0.0367 & +0.1347 & +0.1365 & +0.0354 & +0.0386 & 0.5236 \\

\bottomrule
\end{tabular}
}
\end{table*}

%% file: figures/kaito_creator_exposure_shares.tex
\begin{figure}[t]
    \centering
    \includegraphics[width=\columnwidth]{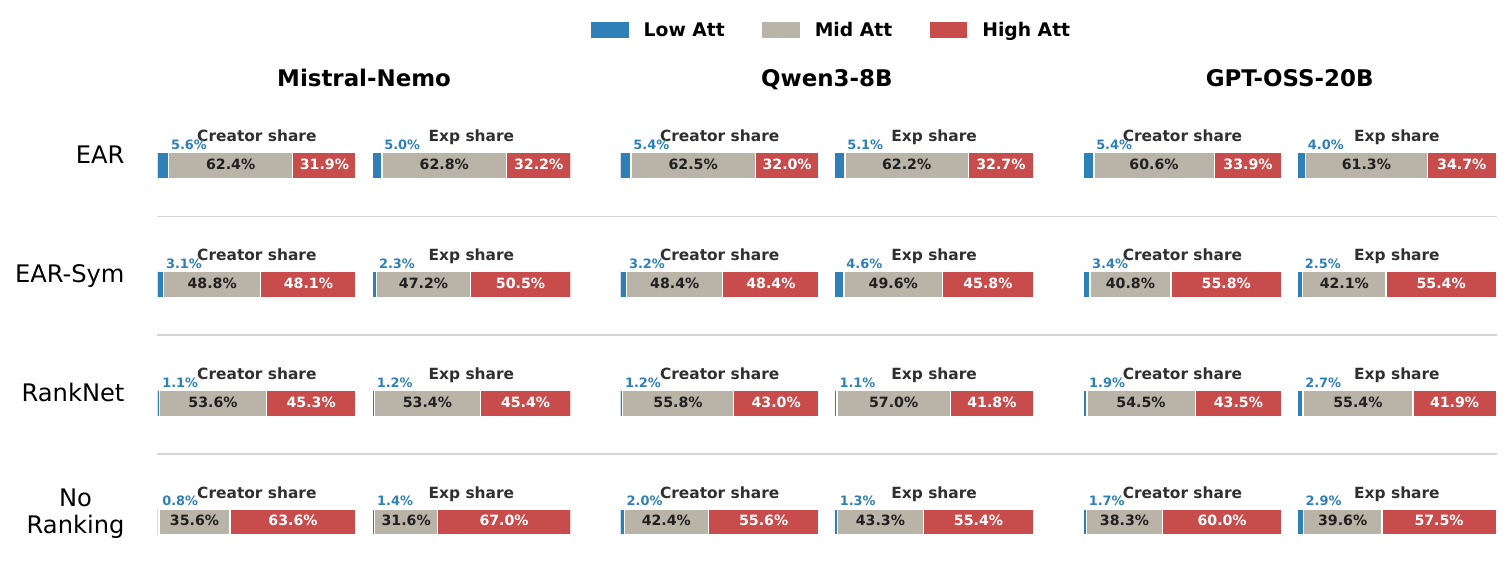}
    \caption{
Creator representation and position discounted exposure across
attention groups on Kaito for different ranking methods and generators.
}
    \Description{Grid of stacked bars comparing low-, mid-, and high-attention creator shares and position-discounted exposure shares for four ranking methods and three generators. EAR gives the mid-attention group the largest share across generators.}
    \label{fig:study_a_exposure_groups}

\end{figure}

%% file: figures/kaito_textual_visibility.tex
\begin{figure}[t]
    \centering
    \includegraphics[width=\columnwidth]{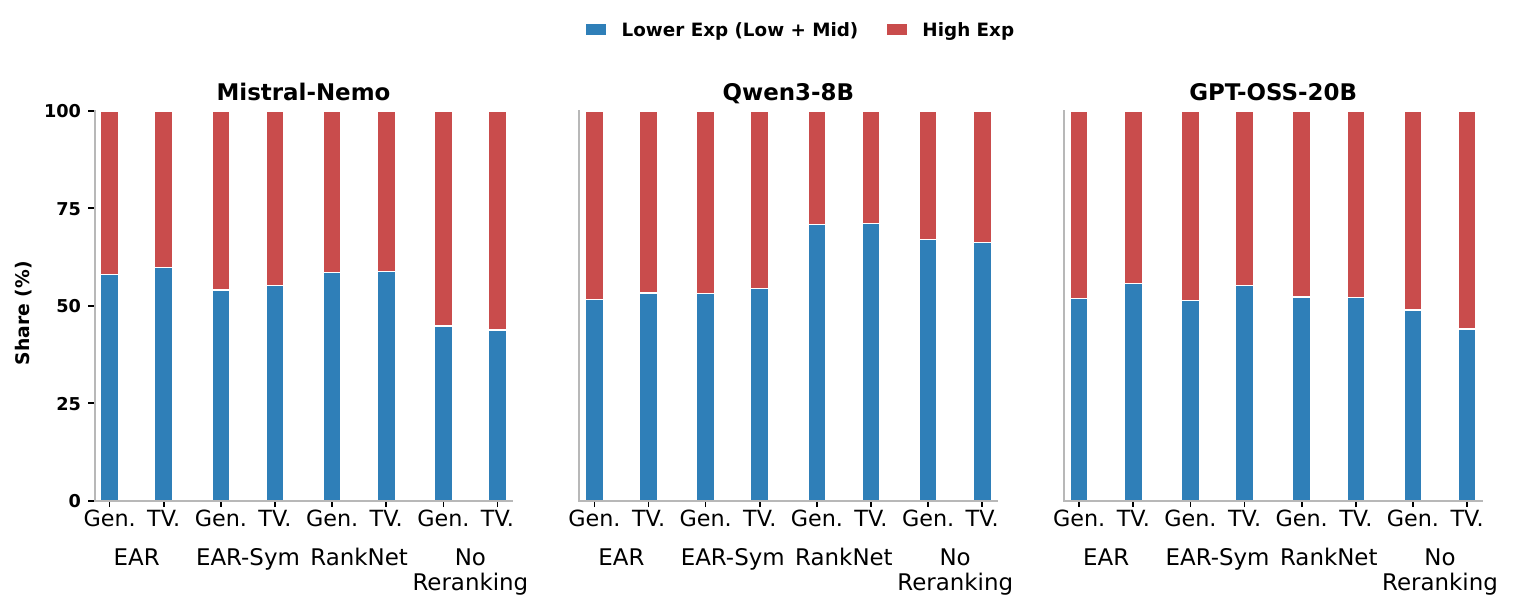}
    \caption{
    Generated share and textual visibility across exposure groups on the Kaito dataset.
    Low- and mid-exposure creators are combined as \emph{Lower Exposure};
    Gen.\ denotes generated share and TV.\ textual visibility.
    }
    \Description{Three panels, one per generator, compare the share of generated creators with their share of response text for four ranking methods. Each bar is divided into lower- and high-exposure creator groups.}
    \label{fig:textual_visibility}

\end{figure}

%% file: figures/kaito_creator_selection_odds_ratios.tex
\begin{figure}[ht!]
    \centering
    \includegraphics[
        width=\columnwidth,
    ]{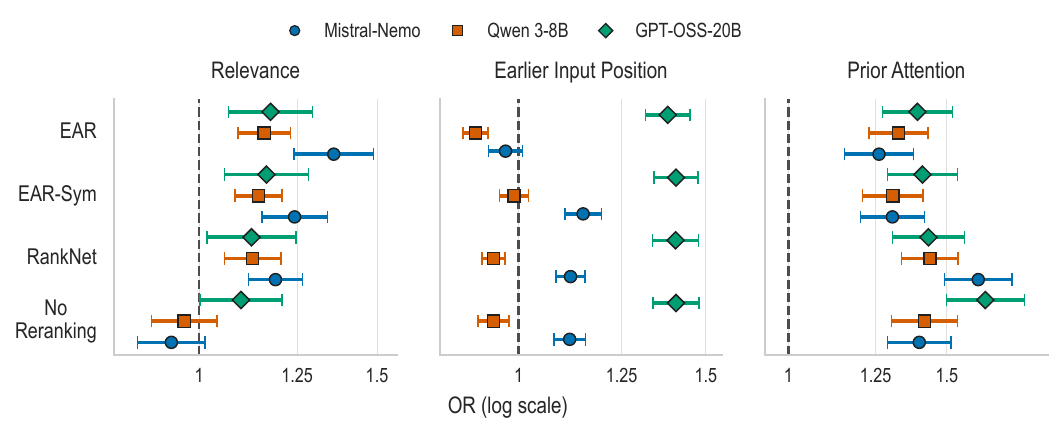}
    \caption{
    Adjusted ORs for LLM creator selection on Kaito.
    Bars show 95\% CIs; the dashed line marks OR$=1$.
    }
    \Description{Three-panel forest plot of adjusted odds ratios for creator selection by relevance, earlier input position, and prior attention. Estimates are shown for four ranking methods and three generators; horizontal bars show 95 percent confidence intervals, and a dashed line marks an odds ratio of one.}
    \label{fig:selection_or}
\end{figure}

%% file: figures/kaito_position_selection_rates.tex
\begin{figure}[t]
    \centering
    \includegraphics[
        width=\columnwidth,
        height=0.18\textheight,
        keepaspectratio
    ]{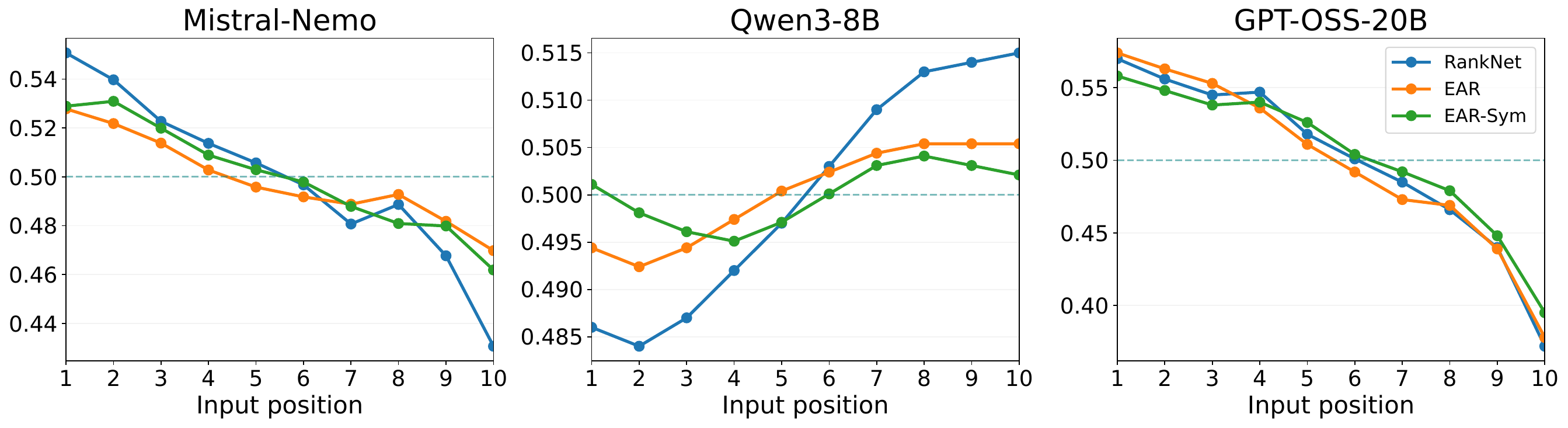}
    \caption{Creator selection rate by input position on Kaito.
    The dashed line denotes the position-neutral rate of $0.5$.}
    \Description{Three line charts show creator selection rate across input positions one through ten for Mistral-Nemo, Qwen3-8B, and GPT-OSS-20B under three ranking methods. A dashed horizontal line in each chart marks the position-neutral rate of 0.5.}
    \label{fig:position_sensitivity}
\end{figure}

%% file: main.bbl
\begin{thebibliography}{30}


\ifx \showCODEN    \undefined \def \showCODEN     #1{\unskip}     \fi
\ifx \showISBNx    \undefined \def \showISBNx     #1{\unskip}     \fi
\ifx \showISBNxiii \undefined \def \showISBNxiii  #1{\unskip}     \fi
\ifx \showISSN     \undefined \def \showISSN      #1{\unskip}     \fi
\ifx \showLCCN     \undefined \def \showLCCN      #1{\unskip}     \fi
\ifx \shownote     \undefined \def \shownote      #1{#1}          \fi
\ifx \showarticletitle \undefined \def \showarticletitle #1{#1}   \fi
\ifx \showURL      \undefined \def \showURL       {\relax}        \fi
\providecommand\bibfield[2]{#2}
\providecommand\bibinfo[2]{#2}
\providecommand\natexlab[1]{#1}
\providecommand\showeprint[2][]{arXiv:#2}
\makeatletter
\@ifundefined{NAT@parse@date}{}{\let\NAT@parse@date@orig\NAT@parse@date}
\@ifundefined{NAT@parse@date}{}{\def\NAT@parse@date#1#2#3#4#5#6@@{\NAT@parse@date@orig#1#2#3#4#5#6@@\def\NAT@tempyear{0000}\def\NAT@tempexlab{{?}}\ifx\NAT@year\NAT@tempyear\ifx\NAT@exlab\NAT@tempexlab\def\NAT@date{[n.\,d.]}\else\edef\NAT@date{[n.\,d.]\NAT@exlab}\fi\fi}}
\makeatother

\bibitem[Aggarwal et~al\mbox{.}(2024)]%
        {aggarwal2024geo}
\bibfield{author}{\bibinfo{person}{Pranjal Aggarwal}, \bibinfo{person}{Vishvak
  Murahari}, \bibinfo{person}{Tanmay Rajpurohit}, \bibinfo{person}{Ashwin
  Kalyan}, \bibinfo{person}{Karthik Narasimhan}, {and} \bibinfo{person}{Ameet
  Deshpande}.} \bibinfo{year}{2024}\natexlab{}.
\newblock \showarticletitle{GEO: Generative engine optimization}. In
  \bibinfo{booktitle}{\emph{Proceedings of the 30th ACM SIGKDD conference on
  knowledge discovery and data mining}}. \bibinfo{pages}{5--16}.
\newblock


\bibitem[Alipour et~al\mbox{.}(2026)]%
        {attentionbecomesexposure}
\bibfield{author}{\bibinfo{person}{Shayan Alipour}, \bibinfo{person}{Mehdi
  Kargar}, {and} \bibinfo{person}{Morteza Zihayat}.}
  \bibinfo{year}{2026}\natexlab{}.
\newblock \showarticletitle{When Attention Becomes Exposure in Generative
  Search}. In \bibinfo{booktitle}{\emph{Advances in Information Retrieval: 48th
  European Conference on Information Retrieval, ECIR 2026, Delft, The
  Netherlands, March 29 – April 2, 2026, Proceedings, Part III}} (Delft, The
  Netherlands). \bibinfo{publisher}{Springer-Verlag}, \bibinfo{address}{Berlin,
  Heidelberg}, \bibinfo{pages}{521–528}.
\newblock
\showISBNx{978-3-032-21323-5}
\href{https://doi.org/10.1007/978-3-032-21324-2_39}{doi:\nolinkurl{10.1007/978-3-032-21324-2_39}}


\bibitem[Avula et~al\mbox{.}(2025)]%
        {avula2025measuring}
\bibfield{author}{\bibinfo{person}{Sandeep Avula}, \bibinfo{person}{Chia-Jung
  Lee}, \bibinfo{person}{Rongting Zhang}, {and} \bibinfo{person}{Vanessa
  Murdock}.} \bibinfo{year}{2025}\natexlab{}.
\newblock \showarticletitle{Measuring the Fairness Gap Between Retrieval and
  Generation in RAG Systems using a Cognitive Complexity Framework}. In
  \bibinfo{booktitle}{\emph{Proceedings of the 48th International ACM SIGIR
  Conference on Research and Development in Information Retrieval}}.
  \bibinfo{publisher}{ACM}, \bibinfo{pages}{2994--2998}.
\newblock
\href{https://doi.org/10.1145/3726302.3730230}{doi:\nolinkurl{10.1145/3726302.3730230}}


\bibitem[Beutel et~al\mbox{.}(2019)]%
        {beutel2019fairness}
\bibfield{author}{\bibinfo{person}{Alex Beutel}, \bibinfo{person}{Jilin Chen},
  \bibinfo{person}{Tulsee Doshi}, \bibinfo{person}{Hai Qian},
  \bibinfo{person}{Li Wei}, \bibinfo{person}{Yi Wu}, \bibinfo{person}{Lukasz
  Heldt}, \bibinfo{person}{Zhe Zhao}, \bibinfo{person}{Lichan Hong},
  \bibinfo{person}{Ed~H Chi}, {et~al\mbox{.}}} \bibinfo{year}{2019}\natexlab{}.
\newblock \showarticletitle{Fairness in recommendation ranking through pairwise
  comparisons}. In \bibinfo{booktitle}{\emph{Proceedings of the 25th ACM SIGKDD
  international conference on knowledge discovery \& data mining}}.
  \bibinfo{pages}{2212--2220}.
\newblock


\bibitem[Biega et~al\mbox{.}(2018)]%
        {biega2018equity}
\bibfield{author}{\bibinfo{person}{Asia~J. Biega}, \bibinfo{person}{Krishna~P.
  Gummadi}, {and} \bibinfo{person}{Gerhard Weikum}.}
  \bibinfo{year}{2018}\natexlab{}.
\newblock \showarticletitle{Equity of Attention: Amortizing Individual Fairness
  in Rankings}. In \bibinfo{booktitle}{\emph{Proceedings of the 41st
  International ACM SIGIR Conference on Research and Development in Information
  Retrieval}}. \bibinfo{publisher}{ACM}, \bibinfo{pages}{405--414}.
\newblock
\href{https://doi.org/10.1145/3209978.3210063}{doi:\nolinkurl{10.1145/3209978.3210063}}


\bibitem[Bigdeli et~al\mbox{.}(2023)]%
        {bigdeli2023debiasing}
\bibfield{author}{\bibinfo{person}{Amin Bigdeli}, \bibinfo{person}{Negar
  Arabzadeh}, \bibinfo{person}{Shirin Seyedsalehi}, \bibinfo{person}{Bhaskar
  Mitra}, \bibinfo{person}{Morteza Zihayat}, {and} \bibinfo{person}{Ebrahim
  Bagheri}.} \bibinfo{year}{2023}\natexlab{}.
\newblock \showarticletitle{De-biasing relevance judgements for fair ranking}.
  In \bibinfo{booktitle}{\emph{European Conference on Information Retrieval}}.
  Springer, \bibinfo{pages}{350--358}.
\newblock


\bibitem[Boratto et~al\mbox{.}(2021)]%
        {boratto2021connecting}
\bibfield{author}{\bibinfo{person}{Ludovico Boratto}, \bibinfo{person}{Gianni
  Fenu}, {and} \bibinfo{person}{Mirko Marras}.}
  \bibinfo{year}{2021}\natexlab{}.
\newblock \showarticletitle{Connecting user and item perspectives in popularity
  debiasing for collaborative recommendation}.
\newblock \bibinfo{journal}{\emph{Information Processing \& Management}}
  \bibinfo{volume}{58}, \bibinfo{number}{1} (\bibinfo{year}{2021}),
  \bibinfo{pages}{102387}.
\newblock


\bibitem[Burges et~al\mbox{.}(2005)]%
        {burges2005learning}
\bibfield{author}{\bibinfo{person}{Chris Burges}, \bibinfo{person}{Tal Shaked},
  \bibinfo{person}{Erin Renshaw}, \bibinfo{person}{Ari Lazier},
  \bibinfo{person}{Matt Deeds}, \bibinfo{person}{Nicole Hamilton}, {and}
  \bibinfo{person}{Greg Hullender}.} \bibinfo{year}{2005}\natexlab{}.
\newblock \showarticletitle{Learning to rank using gradient descent}. In
  \bibinfo{booktitle}{\emph{Proceedings of the 22nd International Conference on
  Machine Learning}} (Bonn, Germany) \emph{(\bibinfo{series}{ICML '05})}.
  \bibinfo{publisher}{Association for Computing Machinery},
  \bibinfo{address}{New York, NY, USA}, \bibinfo{pages}{89–96}.
\newblock
\showISBNx{1595931805}
\href{https://doi.org/10.1145/1102351.1102363}{doi:\nolinkurl{10.1145/1102351.1102363}}


\bibitem[Chen et~al\mbox{.}(2024)]%
        {chen2024benchmarking}
\bibfield{author}{\bibinfo{person}{Jiawei Chen}, \bibinfo{person}{Hongyu Lin},
  \bibinfo{person}{Xianpei Han}, {and} \bibinfo{person}{Le Sun}.}
  \bibinfo{year}{2024}\natexlab{}.
\newblock \showarticletitle{Benchmarking large language models in
  retrieval-augmented generation}. In \bibinfo{booktitle}{\emph{Proceedings of
  the AAAI conference on artificial intelligence}}, Vol.~\bibinfo{volume}{38}.
  \bibinfo{pages}{17754--17762}.
\newblock


\bibitem[Chen et~al\mbox{.}(2025)]%
        {chen2025creator}
\bibfield{author}{\bibinfo{person}{Xiaoshuang Chen}, \bibinfo{person}{Yibo
  Wang}, \bibinfo{person}{Yao Wang}, \bibinfo{person}{Husheng Liu},
  \bibinfo{person}{Kaiqiao Zhan}, \bibinfo{person}{Ben Wang}, {and}
  \bibinfo{person}{Kun Gai}.} \bibinfo{year}{2025}\natexlab{}.
\newblock \showarticletitle{Creator-Side Recommender System: Challenges,
  Designs, and Applications}. In \bibinfo{booktitle}{\emph{Companion
  Proceedings of the ACM on Web Conference 2025}} (Sydney NSW, Australia)
  \emph{(\bibinfo{series}{WWW '25})}. \bibinfo{publisher}{Association for
  Computing Machinery}, \bibinfo{address}{New York, NY, USA},
  \bibinfo{pages}{162–170}.
\newblock
\showISBNx{9798400713316}
\href{https://doi.org/10.1145/3701716.3715215}{doi:\nolinkurl{10.1145/3701716.3715215}}


\bibitem[Ge et~al\mbox{.}(2021)]%
        {ge2021towards}
\bibfield{author}{\bibinfo{person}{Yingqiang Ge}, \bibinfo{person}{Shuchang
  Liu}, \bibinfo{person}{Ruoyuan Gao}, \bibinfo{person}{Yikun Xian},
  \bibinfo{person}{Yunqi Li}, \bibinfo{person}{Xiangyu Zhao},
  \bibinfo{person}{Changhua Pei}, \bibinfo{person}{Fei Sun},
  \bibinfo{person}{Junfeng Ge}, \bibinfo{person}{Wenwu Ou}, {and}
  \bibinfo{person}{Yongfeng Zhang}.} \bibinfo{year}{2021}\natexlab{}.
\newblock \showarticletitle{Towards Long-term Fairness in Recommendation}. In
  \bibinfo{booktitle}{\emph{Proceedings of the 14th ACM International
  Conference on Web Search and Data Mining}}. \bibinfo{pages}{445--453}.
\newblock


\bibitem[Ionescu et~al\mbox{.}(2023)]%
        {ionescu2023group}
\bibfield{author}{\bibinfo{person}{Stefania Ionescu}, \bibinfo{person}{Aniko
  Hannak}, {and} \bibinfo{person}{Nicolo Pagan}.}
  \bibinfo{year}{2023}\natexlab{}.
\newblock \showarticletitle{Group Fairness for Content Creators: the Role of
  Human and Algorithmic Biases under Popularity-based Recommendations}. In
  \bibinfo{booktitle}{\emph{Proceedings of the 17th ACM Conference on
  Recommender Systems}} (Singapore, Singapore) \emph{(\bibinfo{series}{RecSys
  '23})}. \bibinfo{publisher}{Association for Computing Machinery},
  \bibinfo{address}{New York, NY, USA}, \bibinfo{pages}{863–870}.
\newblock
\showISBNx{9798400702419}
\href{https://doi.org/10.1145/3604915.3608841}{doi:\nolinkurl{10.1145/3604915.3608841}}


\bibitem[Kim et~al\mbox{.}(2026)]%
        {kim2026sageo}
\bibfield{author}{\bibinfo{person}{Sunghwan Kim}, \bibinfo{person}{Wooseok
  Jeong}, \bibinfo{person}{Serin Kim}, \bibinfo{person}{Sangam Lee}, {and}
  \bibinfo{person}{Dongha Lee}.} \bibinfo{year}{2026}\natexlab{}.
\newblock \showarticletitle{Sageo arena: A realistic environment for evaluating
  search-augmented generative engine optimization}. In
  \bibinfo{booktitle}{\emph{Proceedings of the 32nd ACM SIGKDD Conference on
  Knowledge Discovery and Data Mining V. 2}}. \bibinfo{pages}{2342--2353}.
\newblock


\bibitem[Kim and Diaz(2025)]%
        {kim2025towards}
\bibfield{author}{\bibinfo{person}{To~Eun Kim} {and} \bibinfo{person}{Fernando
  Diaz}.} \bibinfo{year}{2025}\natexlab{}.
\newblock \showarticletitle{Towards Fair RAG: On the Impact of Fair Ranking in
  Retrieval-Augmented Generation}. In \bibinfo{booktitle}{\emph{Proceedings of
  the 2025 International ACM SIGIR Conference on Innovative Concepts and
  Theories in Information Retrieval}}. \bibinfo{publisher}{ACM},
  \bibinfo{pages}{33--43}.
\newblock
\href{https://doi.org/10.1145/3731120.3744599}{doi:\nolinkurl{10.1145/3731120.3744599}}


\bibitem[Kotary et~al\mbox{.}(2022)]%
        {kotary2022end}
\bibfield{author}{\bibinfo{person}{James Kotary}, \bibinfo{person}{Ferdinando
  Fioretto}, \bibinfo{person}{Pascal Van~Hentenryck}, {and}
  \bibinfo{person}{Ziwei Zhu}.} \bibinfo{year}{2022}\natexlab{}.
\newblock \showarticletitle{End-to-end learning for fair ranking systems}. In
  \bibinfo{booktitle}{\emph{Proceedings of the ACM Web Conference 2022}}.
  \bibinfo{pages}{3520--3530}.
\newblock


\bibitem[Lewis et~al\mbox{.}(2020)]%
        {lewis2020rag}
\bibfield{author}{\bibinfo{person}{Patrick Lewis}, \bibinfo{person}{Ethan
  Perez}, \bibinfo{person}{Aleksandra Piktus}, \bibinfo{person}{Fabio Petroni},
  \bibinfo{person}{Vladimir Karpukhin}, \bibinfo{person}{Naman Goyal},
  \bibinfo{person}{Heinrich K{\"u}ttler}, \bibinfo{person}{Mike Lewis},
  \bibinfo{person}{Wen-tau Yih}, \bibinfo{person}{Tim Rockt{\"a}schel},
  {et~al\mbox{.}}} \bibinfo{year}{2020}\natexlab{}.
\newblock \showarticletitle{Retrieval-augmented generation for
  knowledge-intensive nlp tasks}.
\newblock \bibinfo{journal}{\emph{Advances in neural information processing
  systems}}  \bibinfo{volume}{33} (\bibinfo{year}{2020}),
  \bibinfo{pages}{9459--9474}.
\newblock


\bibitem[Li et~al\mbox{.}(2026a)]%
        {li2026posthoc}
\bibfield{author}{\bibinfo{person}{Jingzhi Li}, \bibinfo{person}{Zhiyong
  Cheng}, \bibinfo{person}{Richang Hong}, {and} \bibinfo{person}{Meng Wang}.}
  \bibinfo{year}{2026}\natexlab{a}.
\newblock \showarticletitle{Post-hoc Provider Fairness Adaptation via
  Hierarchical Exposure Alignment}. In \bibinfo{booktitle}{\emph{Proceedings of
  the 49th International ACM SIGIR Conference on Research and Development in
  Information Retrieval}}. \bibinfo{publisher}{ACM}, \bibinfo{pages}{924--934}.
\newblock
\href{https://doi.org/10.1145/3805712.3809597}{doi:\nolinkurl{10.1145/3805712.3809597}}


\bibitem[Li et~al\mbox{.}(2026b)]%
        {li2026creator}
\bibfield{author}{\bibinfo{person}{Wenjing Li}, \bibinfo{person}{Jiang Rong},
  \bibinfo{person}{Yao Hu}, \bibinfo{person}{Zhenzhe Zheng}, {and}
  \bibinfo{person}{Fan Wu}.} \bibinfo{year}{2026}\natexlab{b}.
\newblock \showarticletitle{A Creator-Aware Recommendation System for Content
  Platforms}. In \bibinfo{booktitle}{\emph{Proceedings of the ACM Web
  Conference 2026}} (United Arab Emirates) \emph{(\bibinfo{series}{WWW '26})}.
  \bibinfo{publisher}{Association for Computing Machinery},
  \bibinfo{address}{New York, NY, USA}, \bibinfo{pages}{8274–8284}.
\newblock
\showISBNx{9798400723070}
\href{https://doi.org/10.1145/3774904.3792828}{doi:\nolinkurl{10.1145/3774904.3792828}}


\bibitem[Lin et~al\mbox{.}(2022)]%
        {lin2022quantifying}
\bibfield{author}{\bibinfo{person}{Allen Lin}, \bibinfo{person}{Jianling Wang},
  \bibinfo{person}{Ziwei Zhu}, {and} \bibinfo{person}{James Caverlee}.}
  \bibinfo{year}{2022}\natexlab{}.
\newblock \showarticletitle{Quantifying and mitigating popularity bias in
  conversational recommender systems}. In \bibinfo{booktitle}{\emph{Proceedings
  of the 31st ACM international conference on information \& knowledge
  management}}. \bibinfo{pages}{1238--1247}.
\newblock


\bibitem[Mahapatra et~al\mbox{.}(2023)]%
        {mahapatra2023querywise}
\bibfield{author}{\bibinfo{person}{Debabrata Mahapatra},
  \bibinfo{person}{Chaosheng Dong}, {and} \bibinfo{person}{Michinari Momma}.}
  \bibinfo{year}{2023}\natexlab{}.
\newblock \showarticletitle{Querywise fair learning to rank through
  multi-objective optimization}. In \bibinfo{booktitle}{\emph{Proceedings of
  the 29th ACM SIGKDD Conference on Knowledge Discovery and Data Mining}}.
  \bibinfo{pages}{1653--1664}.
\newblock


\bibitem[Marras et~al\mbox{.}(2022)]%
        {marras2022regulating}
\bibfield{author}{\bibinfo{person}{Mirko Marras}, \bibinfo{person}{Ludovico
  Boratto}, \bibinfo{person}{Guilherme Ramos}, {and} \bibinfo{person}{Gianni
  Fenu}.} \bibinfo{year}{2022}\natexlab{}.
\newblock \showarticletitle{Regulating group exposure for item providers in
  recommendation}. In \bibinfo{booktitle}{\emph{Proceedings of the 45th
  International ACM SIGIR Conference on research and development in information
  retrieval}}. \bibinfo{pages}{1839--1843}.
\newblock


\bibitem[Naeimi and Chehreghani(2026)]%
        {naeimi2026pbiloss}
\bibfield{author}{\bibinfo{person}{Mohammad Naeimi} {and}
  \bibinfo{person}{Mostafa~Haghir Chehreghani}.}
  \bibinfo{year}{2026}\natexlab{}.
\newblock \showarticletitle{PBiLoss: Popularity-aware regularization to improve
  fairness in graph-based recommender systems}.
\newblock \bibinfo{journal}{\emph{Applied Soft Computing}}
  (\bibinfo{year}{2026}), \bibinfo{pages}{115449}.
\newblock


\bibitem[Naghiaei et~al\mbox{.}(2022)]%
        {naghiaei2022cpfair}
\bibfield{author}{\bibinfo{person}{Mohammadmehdi Naghiaei},
  \bibinfo{person}{Hossein~A. Rahmani}, {and} \bibinfo{person}{Yashar
  Deldjoo}.} \bibinfo{year}{2022}\natexlab{}.
\newblock \showarticletitle{CPFair: Personalized Consumer and Producer Fairness
  Re-ranking for Recommender Systems}. In \bibinfo{booktitle}{\emph{Proceedings
  of the 45th International ACM SIGIR Conference on Research and Development in
  Information Retrieval}}. \bibinfo{publisher}{ACM}, \bibinfo{pages}{770--779}.
\newblock
\href{https://doi.org/10.1145/3477495.3531959}{doi:\nolinkurl{10.1145/3477495.3531959}}


\bibitem[Qi et~al\mbox{.}(2022)]%
        {qi2022profairrec}
\bibfield{author}{\bibinfo{person}{Tao Qi}, \bibinfo{person}{Fangzhao Wu},
  \bibinfo{person}{Chuhan Wu}, \bibinfo{person}{Peijie Sun},
  \bibinfo{person}{Le Wu}, \bibinfo{person}{Xiting Wang},
  \bibinfo{person}{Yongfeng Huang}, {and} \bibinfo{person}{Xing Xie}.}
  \bibinfo{year}{2022}\natexlab{}.
\newblock \showarticletitle{ProFairRec: Provider Fairness-aware News
  Recommendation}. In \bibinfo{booktitle}{\emph{Proceedings of the 45th
  International ACM SIGIR Conference on Research and Development in Information
  Retrieval}}. \bibinfo{publisher}{ACM}, \bibinfo{pages}{1164--1173}.
\newblock
\href{https://doi.org/10.1145/3477495.3532046}{doi:\nolinkurl{10.1145/3477495.3532046}}


\bibitem[Rhee et~al\mbox{.}(2022)]%
        {rhee2022countering}
\bibfield{author}{\bibinfo{person}{Wondo Rhee}, \bibinfo{person}{Sung~Min Cho},
  {and} \bibinfo{person}{Bongwon Suh}.} \bibinfo{year}{2022}\natexlab{}.
\newblock \showarticletitle{Countering Popularity Bias by Regularizing Score
  Differences}. In \bibinfo{booktitle}{\emph{Proceedings of the 16th ACM
  Conference on Recommender Systems}}. \bibinfo{publisher}{ACM},
  \bibinfo{pages}{145--155}.
\newblock
\href{https://doi.org/10.1145/3523227.3546757}{doi:\nolinkurl{10.1145/3523227.3546757}}


\bibitem[Singh and Joachims(2018)]%
        {singh2018fairness}
\bibfield{author}{\bibinfo{person}{Ashudeep Singh} {and}
  \bibinfo{person}{Thorsten Joachims}.} \bibinfo{year}{2018}\natexlab{}.
\newblock \showarticletitle{Fairness of Exposure in Rankings}. In
  \bibinfo{booktitle}{\emph{Proceedings of the 24th ACM SIGKDD International
  Conference on Knowledge Discovery and Data Mining}}.
  \bibinfo{publisher}{ACM}, \bibinfo{pages}{2219--2228}.
\newblock
\href{https://doi.org/10.1145/3219819.3220088}{doi:\nolinkurl{10.1145/3219819.3220088}}


\bibitem[Vishwakarma et~al\mbox{.}(2026)]%
        {vishwakarma2026what}
\bibfield{author}{\bibinfo{person}{Rahul Vishwakarma},
  \bibinfo{person}{Shushant Kumar}, {and} \bibinfo{person}{Ratnesh Jamidar}.}
  \bibinfo{year}{2026}\natexlab{}.
\newblock \showarticletitle{What Gets Cited: Competitive GEO in AI Answer
  Engines}. In \bibinfo{booktitle}{\emph{Proceedings of the 49th International
  ACM SIGIR Conference on Research and Development in Information Retrieval}}
  (Australia) \emph{(\bibinfo{series}{SIGIR '26})}.
  \bibinfo{publisher}{Association for Computing Machinery},
  \bibinfo{address}{New York, NY, USA}, \bibinfo{pages}{4950–4954}.
\newblock
\showISBNx{9798400725999}
\href{https://doi.org/10.1145/3805712.3808445}{doi:\nolinkurl{10.1145/3805712.3808445}}


\bibitem[Wang et~al\mbox{.}(2024)]%
        {wang2024searching}
\bibfield{author}{\bibinfo{person}{Xiaohua Wang}, \bibinfo{person}{Zhenghua
  Wang}, \bibinfo{person}{Xuan Gao}, \bibinfo{person}{Feiran Zhang},
  \bibinfo{person}{Yixin Wu}, \bibinfo{person}{Zhibo Xu},
  \bibinfo{person}{Tianyuan Shi}, \bibinfo{person}{Zhengyuan Wang},
  \bibinfo{person}{Shizheng Li}, \bibinfo{person}{Qi Qian}, {et~al\mbox{.}}}
  \bibinfo{year}{2024}\natexlab{}.
\newblock \showarticletitle{Searching for best practices in retrieval-augmented
  generation}. In \bibinfo{booktitle}{\emph{Proceedings of the 2024 conference
  on empirical methods in natural language processing}}.
  \bibinfo{pages}{17716--17736}.
\newblock


\bibitem[Wu et~al\mbox{.}(2023)]%
        {wu2023multi}
\bibfield{author}{\bibinfo{person}{Haolun Wu}, \bibinfo{person}{Chen Ma},
  \bibinfo{person}{Bhaskar Mitra}, \bibinfo{person}{Fernando Diaz}, {and}
  \bibinfo{person}{Xue Liu}.} \bibinfo{year}{2023}\natexlab{}.
\newblock \showarticletitle{A Multi-Objective Optimization Framework for
  Multi-Stakeholder Fairness-Aware Recommendation}.
\newblock \bibinfo{journal}{\emph{ACM Transactions on Information Systems}}
  \bibinfo{volume}{41}, \bibinfo{number}{2} (\bibinfo{year}{2023}),
  \bibinfo{pages}{47:1--47:29}.
\newblock


\bibitem[Xu et~al\mbox{.}(2023)]%
        {xu2023pmmf}
\bibfield{author}{\bibinfo{person}{Chen Xu}, \bibinfo{person}{Sirui Chen},
  \bibinfo{person}{Jun Xu}, \bibinfo{person}{Weiran Shen},
  \bibinfo{person}{Xiao Zhang}, \bibinfo{person}{Gang Wang}, {and}
  \bibinfo{person}{Zhenhua Dong}.} \bibinfo{year}{2023}\natexlab{}.
\newblock \showarticletitle{P-MMF: Provider max-min fairness re-ranking in
  recommender system}. In \bibinfo{booktitle}{\emph{Proceedings of the ACM Web
  Conference 2023}}. \bibinfo{pages}{3701--3711}.
\newblock


\end{thebibliography}
